\documentclass[11pt]{article}
\usepackage{latexstyle} 
\usepackage[letterpaper,margin=1in]{geometry} 
\usepackage{tikz}
\usepackage{verbatim}
\usepackage{cancel}
\usepackage{titling}
\usepackage{thm-restate}
\usepackage{microtype}
\usepackage{mleftright}
\usepackage{enumitem}
\usepackage{tikz}
\usepackage[utf8]{inputenc}
\usepackage[T1]{fontenc}
\usepackage{pgfplotstable}

\usepackage{cleveref}
\crefname{remark}{remark}{remarks}
\Crefname{remark}{Remark}{Remarks}
\crefname{claim}{claim}{claims}
\Crefname{claim}{Claim}{Claims}

\newcommand{\hide}[1]{}

\newcommand{\bkt}{\mathsf{bk}}
\newcommand{\order}{\mathsf{order}}
\newcommand{\MC}{\mathsf{MC}}

\newcommand{\Sym}{\mathrm{Sym}}

\newcommand{\cut}{\mathrm{cut}}
\newcommand{\NT}{\textsc{NetTest}}
\newcommand{\vfs}{V^{(\mathsf{fs})}}

\newcommand{\rep}{\mathsf{rep}}
\newcommand{\sampath}[1]{} 
\newcommand{\bvfs}{\bV^{(\mathsf{fs})}}
\newcommand{\vbad}{V^{\mathsf{bad}}}
\newcommand{\emiss}{E^{\mathsf{miss}}}
\newcommand{\cross}{\mathsf{cross}}
\newcommand{\INTT}{\textsc{IntervalTest}}

\tikzset{
  vertex/.style = {shape=circle, draw, minimum size=5mm, inner sep=0pt, font=\small},
  blue_v/.style = {vertex, fill=blue!20, draw=blue},
  moved_blue_v/.style = {vertex, fill=blue!70, thick,draw=blue!90,text=white},
  red_v/.style = {vertex, fill=red!20, draw=red},
  black_v/.style = {vertex, fill=lightgray, draw=black, }, 
  directed_edge/.style = {->, >=stealth, thick, shorten >=1pt, shorten <=1pt},
}

\title{Interval Graph Testing}
\author{
  Yiqiao Bao\\
  University of Pennsylvania\\
  \texttt{shirleyy.bao@gmail.com}
  \and
  Sampath Kannan\\
  University of Pennsylvania\\
  \texttt{kannan@engineering.upenn.edu}
}
\date{}
\begin{document}

\maketitle

\begin{abstract}
A graph is an interval graph if its vertices can be assigned intervals on the real line so
that two vertices are adjacent if and only if their intervals intersect. We study the problem of
testing whether a graph is an interval graph in the dense graph model, where a graph on $n$
vertices is $\eps$-far from being an interval graph if at least $\eps n^2$ edges must be added or
removed to make it one. We give a tester that samples $O(\log^2(1/\eps)/\eps^5)$ vertices,
independent of $n$, improving the previous bound of $O(1/\eps^{30})$ due to de Joannis de
Verclos. 
\end{abstract}
\thispagestyle{empty}
\newpage

\section{Introduction}\label{sec:intro}

A graph $G=(V,E)$ is an \emph{interval graph} if every vertex $v$ can be assigned a closed
interval $I_v\subseteq\mathbb{R}$ so that two vertices are adjacent if and only if their
intervals intersect. Interval graphs were introduced by Haj\'os~\cite{Haj57}, and soon
afterwards Benzer~\cite{Ben59} used them to argue, from overlap data between mutations,
that the fine structure of the gene is linear. Since then they have become a standard model
for data governed by a hidden linear order. Examples include time intervals in scheduling
and resource-allocation problems, the ordering of archaeological finds by their periods of
use (seriation)~\cite{Ken69}, and the physical mapping of DNA, where overlapping fragments
must be placed along a chromosome~\cite{Kar93}.

Interval graphs are also among the best-understood classes of graphs. Lekkerkerker and
Boland~\cite{LB62} showed that a graph is an interval graph if and only if it is chordal and
contains no asteroidal triple, and they determined its minimal forbidden induced subgraphs.
Gilmore and Hoffman~\cite{GH64} showed that a graph is an interval graph if and only if it is
chordal and its complement is a comparability graph. Fulkerson and Gross~\cite{FG65} showed
that a graph is an interval graph if and only if its maximal cliques can be ordered so that,
for every vertex, the cliques containing it appear consecutively. This last characterization
underlies the linear-time recognition algorithm of Booth and Lueker~\cite{BL76}. Moreover,
interval graphs are chordal and hence perfect, so many problems that are NP-hard on general
graphs, such as finding a maximum clique, a maximum independent set, or a minimum coloring,
can be solved in linear time on interval graphs~\cite{Gol80}.

Deciding exactly whether a graph is an interval graph requires reading essentially all of
its $\Theta(n^2)$ adjacency entries. For the large data sets that arise in the applications
above, this can be expensive. Exact recognition is also brittle: experimental data, such as
overlaps between DNA fragments or co-occurrences of archaeological finds, contain errors, and
a few erroneous entries can destroy the interval structure even when the underlying linear
order is essentially intact. Property testing~\cite{BLR93,RS96,GGR98} offers a relaxation that
addresses both issues. In the dense graph model~\cite{GGR98}, a graph on $n$ vertices is
\emph{$\eps$-far} from being an interval graph if at least $\eps n^2$ edges must be added or
removed to make it an interval graph. A tester must accept every interval graph and reject
every graph that is $\eps$-far from one, each with probability at least $2/3$; graphs that are
close to interval graphs, such as interval graphs corrupted by a few errors, may be answered
either way. A tester that examines a number of vertices independent of $n$ can therefore serve
as a quick check of whether an interval model is plausible at all, before an expensive
recognition or representation algorithm is run on the entire graph.

Testing interval graphs is also a natural test case for a central question in graph property
testing: can the property be tested with a number of queries independent of $n$, and how
must the complexity then depend on $\eps$? Being an interval graph is a \emph{hereditary}
property, that is, it is closed under taking induced subgraphs. By the general result of Alon
and Shapira~\cite{AS05b}, every hereditary property can be tested with a number of queries
independent of $n$. However, this result relies on Szemer\'edi's regularity lemma, and the
resulting dependence on $1/\eps$ is of tower type. A property is called \emph{easily testable}
if it can be tested with $\poly(1/\eps)$ queries, and determining which hereditary properties
are easily testable has been the subject of a long line of work (see
\Cref{subsec:interval-related}). Interval graphs sit at an interesting point of this landscape.
By the characterization of Gilmore and Hoffman, they are the intersection of the chordal graphs,
which are easily testable~\cite{RdJdV}, and the complements of the comparability graphs, which
are not~\cite{AF15}. Moreover, interval graphs have infinitely many minimal forbidden induced
subgraphs~\cite{LB62}, including all cycles of length at least four, so the standard approach
for testing induced $H$-freeness, which looks for copies of a fixed forbidden subgraph, does not
apply directly. The only previous tester with an explicit polynomial bound, due to de Joannis de
Verclos~\cite{deV}, samples $O(1/\eps^{30})$ vertices.

\subsection{Our Results}\label{subsec:interval-results}

We give a tester whose dependence on $\eps$ is much smaller.

\begin{theorem}\label{thm:main}
Given query access to a graph $G$ and $\eps\in(0,1)$, there is a testing algorithm that outputs
``accept'' with probability at least $99/100$ if $G$ is an interval graph, and outputs
``reject'' with probability at least $4/5$ if $G$ is $\eps$-far from being an interval graph.
The algorithm samples $O(\log^2(1/\eps)/\eps^5)$ vertices.
\end{theorem}

Our tester queries all pairs among the sampled vertices, so its query complexity is
$O(\log^4(1/\eps)/\eps^{10})$. Up to logarithmic factors, \Cref{thm:main} improves the exponent
of $1/\eps$ in the sample complexity from $30$~\cite{deV} to $5$. The tester of~\cite{deV} is
\emph{canonical} in the sense of Goldreich and Trevisan~\cite{GT03}: it samples a set of vertices
and accepts if and only if the induced subgraph is an interval graph, so it has one-sided error.
Our tester has two phases. The second phase is canonical in the same sense, but the first phase,
which checks that a random set of vertices covers most \emph{near-simplicial} vertices, may
reject an interval graph with small probability, so our tester has two-sided error.

\subsection{Technical Overview}\label{subsec:interval-overview}

Our starting point is a characterization of interval graphs by vertex orderings: a graph is an
interval graph if and only if its vertices can be ordered so that there is no \emph{violating
triple}, that is, no $u,v,w$ appearing in this order with $u$ adjacent to $w$ but not to $v$.
We show that a graph that is $\eps$-far from being an interval graph has at least
$\eps^2n^3/4$ violating triples with respect to \emph{every} ordering of its vertices. This does
not immediately give a tester, because violations are defined relative to an ordering that the
tester does not know: a small sample of vertices can typically be ordered so that it contains no
violation, even when the whole graph cannot.

We therefore use a small random set of vertices, the \emph{skeleton} $S$, to pin down an
ordering. If the induced graph $G[S]$ is an interval graph, we fix an ordering $\pi$ of its maximal cliques. A
vertex outside $S$ whose neighborhood in $S$ is not a clique then has an essentially forced
position relative to the skeleton. This places it in a \emph{bucket} determined by $\pi$, and we
classify violating triples according to the buckets they span. The remaining vertices, whose
neighborhoods in $S$ are cliques, are not ordered by the skeleton. With high probability, most
of them are \emph{near-simplicial}, meaning that their neighborhoods in $G$ are nearly cliques.

We handle the near-simplicial vertices through the pseudometric $d(u,v)=|N(u)\Delta N(v)|$.
Generalizing a result of~\cite{deV} for simplicial vertices, we show that in an interval graph
the near-simplicial vertices can be partitioned into a small number of sets of small diameter
under $d$. Hence a small random set of vertices is, with high probability, an \emph{$\eps$-net}
for them. Each near-simplicial vertex then behaves almost like a nearby net vertex, its
\emph{representative}, whose position relative to the skeleton is known. The first phase of the
tester, \NT, checks that a random set of vertices covers most near-simplicial vertices in this
sense. This always holds with high probability in an interval graph, and it is the only source
of two-sided error.

The second phase samples a set of vertices and accepts if and only if the induced subgraph is an
interval graph. To analyze it, we show the following. If $G$ is $\eps$-far from being an interval
graph and the net check passes, then outside a small exceptional set, every vertex is either
ordered by the skeleton or represented by a net vertex, and replacing vertices by their
representatives changes only a small fraction of the edges. Consequently, for every fixed maximal
clique ordering $\pi$ of the skeleton, a random set $T$ of additional vertices contains an
\emph{obstruction} with probability $1-\exp(-\Omega(\eps^2|T|))$: a set of vertices that, together
with $S$, has no interval representation consistent with $\pi$. Since $G[S]$ has at most $|S|!$
maximal clique orderings, a set $T$ of size $O(|S|\log|S|/\eps^2)$ contains an obstruction for all
of them simultaneously, and then $G[S\cup T]$ is not an interval graph. A skeleton of size
$O(\log(1/\eps)/\eps^3)$ suffices, which gives the bound in \Cref{thm:main}.

\subsection{Related Work}\label{subsec:interval-related}
\paragraph{Testable graph properties.}
In the dense graph model, Goldreich, Goldwasser, and Ron~\cite{GGR98} showed that
$k$-colorability, having a clique of size $\rho n$, and having a cut of size $\rho n^2$ can be
tested with $\poly(1/\eps)$ queries. Bender and Ron~\cite{BR02} showed that acyclicity of
directed graphs can be tested with $\tilde{O}(1/\eps^2)$ queries. A line of work then established
that broad classes of graph properties are testable with a number of queries independent of $n$:
first-order properties of the $\exists\forall$ type~\cite{AKFS99}, all properties closed under
removal of edges and vertices~\cite{AS05a}, and all hereditary properties~\cite{AS05b}. This
culminated in an exact characterization of the testable graph properties in terms of
Szemer\'edi's regularity lemma~\cite{AFNS06}. Goldreich and Trevisan~\cite{GT03} showed that
every tester whose query complexity is independent of $n$ can be converted, with a polynomial
increase in complexity, into a canonical tester. In the bounded-degree model, Goldreich and
Ron~\cite{GR02} gave testers whose complexity is independent of $n$ for several properties,
including connectivity and cycle-freeness, and Benjamini, Schramm, and Shapira~\cite{BSS10}
showed that every minor-closed property is testable.

\paragraph{Easily testable hereditary properties.}
Alon and Shapira~\cite{AS06} showed that, for every graph $H$ other than the paths on at most four
vertices, the cycle $C_4$, and their complements, testing induced $H$-freeness with one-sided
error is not easy. Alon and Fox~\cite{AF15} showed that induced $P_4$-freeness is easily
testable, whereas testing perfectness and testing whether a graph is a comparability graph are
not. Gishboliner and Shapira~\cite{GS21} proved that every semi-algebraic graph property is
easily testable. Since interval graphs are defined by intersections of intervals on the line,
this implies that being an interval graph is easily testable, although no explicit exponent of
$1/\eps$ follows. De Joannis de Verclos showed that chordal graphs are easily testable, with a
tester that samples $O(1/\eps^{37})$ vertices~\cite{RdJdV}, and gave a tester for interval graphs
that samples $O(1/\eps^{30})$ vertices~\cite{deV}.

\subsection{Organization}
\Cref{sec:violating-triples} proves the ordering characterization and the lower bound on the
number of violating triples. \Cref{sec:near-simplicial-net} shows that near-simplicial vertices
admit a small net and gives the subroutine \NT. \Cref{sec:bucket} defines the bucket partition
induced by a skeleton and classifies violating triples. \Cref{sec:rep} constructs representatives
for near-simplicial vertices. \Cref{sec:main-lem} proves \Cref{thm:main}.

\subsection{AI Methodology}

The authors formulated the problem and developed the main conceptual ideas and proof
strategies underlying the results, including quantifying the number of violating triples, the skeleton-based bucket partition, the use of
representatives for near-simplicial vertices, and the two-phase structure of the tester.
AI tools were used to assist with some technical details. In particular, AI tools assisted with
the proof of \Cref{lem:small-net-for-near-simplicial}, which shows that the near-simplicial
vertices of an interval graph can be covered by a small net, generalizing the corresponding
result of~\cite{deV} for simplicial vertices. The authors have verified all the arguments in
this paper and take full responsibility for the accuracy of its technical content and its
exposition.
\section{Preliminaries and Notation}

\begin{definition}
    A graph $G$ is an interval graph if and only if there exists a family of intervals
    $\{ I_v \subseteq \mathbb{R} : v \in V \}$
    such that for all distinct $u,v \in V$,
    \[(u,v) \in E
    \iff I_u \cap I_v \neq \varnothing.
    \]
    Such a family of intervals is called an interval representation of $G$. For $\eps\in(0,1)$, a graph is \emph{$\eps$-far from being an interval graph} (or simply \emph{$\eps$-far from interval}) if at least $\eps n^2$ edge modifications are needed to turn it into an interval graph.
\end{definition}


Throughout the paper, we suppose $G=(V,E)$ is a graph on $|V|=n$ vertices. For a vertex $v\in V$, we use $N(v)$ to denote the (closed) neighborhood of $v$, i.e., the set of all vertices adjacent to $v$ together with $v$ itself; for a subset of vertices $S\subset V$, let $N_S(v):=N(v)\cap S$ be the neighborhood of $v$ in $S$. Similarly, for a subset of vertices $T\subset V$, let $N(T):=\bigcup_{v\in T}N(v)$ be the neighborhood of $T$ and let $N_S(T):=N(T)\cap S$ be the neighborhood of $T$ in $S$. Let $G[T]$ denote the subgraph induced on the set $T$.

A \emph{total order} on a finite set of objects $\calO$ is a bijective mapping $\gamma:\calO\to[\,|\calO|\,]$; we say that $a$ \emph{precedes} $b$ if $\gamma(a)<\gamma(b)$. More generally, a \emph{weak order} on $\calO$ is a mapping $\gamma:\calO\to\mathbb{Z}$ that is not necessarily injective. Under a weak order $\gamma$, an element $a$ precedes $b$ if $\gamma(a)<\gamma(b)$, and $a$ and $b$ are \emph{tied} if $\gamma(a)=\gamma(b)$. Thus two elements are incomparable exactly when they are tied; unlike in a general partial order, incomparability is therefore an equivalence relation (in particular, it is transitive), and its equivalence classes, the level sets $\gamma^{-1}(i)$, are linearly ordered by their values $i$. (Weak orders are also known as \emph{total preorders}.) In particular, a total order is exactly an injective weak order with range $[\,|\calO|\,]$. 

\begin{definition}[Maximal cliques]
    For a graph $G$, let 
    \[
    \MC(G)=\{S\subseteq V:G[S]\text{ is a clique, }\forall S'\supsetneq S,\, G[S']\text{ is not a clique}\}
    \]
    be the set of all maximal cliques in $G$. For $A \subseteq V$ we use $\MC(A)$ to denote the set of all maximal cliques in the induced graph $G[A].$
Let $A \subseteq V$ be a subset of vertices.
For each vertex $v \in A$, define
\[
\calC^{(v)} := \{ C \in \MC(A) : v \in C \}
\]
A total order $\pi \in \Sym(\MC(A))$ is called a maximal clique ordering of $A$ if for any $v\in A$, the cliques in $\calC^{(v)}$ appear consecutively in $\pi$. That is, there do not exist three maximal cliques $C_1,C_2,C_3\in\MC(A)$ such that
\[
v\in C_1,v\in C_3,v\notin C_2,\quad\pi(C_1)<\pi(C_2)<\pi(C_3).
\]
\end{definition}



\begin{fact}[Fulkerson--Gross~\cite{FG65}]
    A graph $G$ is an interval graph if and only if it has a maximal clique ordering.
\end{fact}

Throughout the paper, all intervals are closed, and for an interval representation $\{I_v\}_{v\in V}$ we write $I_v=[\ell(v),r(v)]$, i.e., $\ell(v)$ and $r(v)$ denote the left and right endpoints of $I_v$, respectively. We will use the following standard fact, which allows us to assume that no two endpoints coincide.

\begin{fact}[Distinct endpoints; see, e.g.,~\cite{Hanlon82}]\label{fact:distinct-endpoints}
    Every interval graph $G$ on $n$ vertices has an interval representation $\{I_v=[\ell(v),r(v)]\}_{v\in V}$ in which the $2n$ endpoints $\ell(v),r(v)$, $v\in V$, are pairwise distinct. Moreover, these $2n$ endpoints can be taken to be exactly the integers $1,2,\ldots,2n$.
\end{fact}
\begin{proof}
    For completeness, we include the standard perturbation argument. Let $\{I_v=[\ell(v),r(v)]\}_{v\in V}$ be an arbitrary interval representation of $G$, and let $\delta>0$ be such that any two distinct endpoint values differ by more than $\delta$. Assign to the $2n$ endpoints pairwise distinct numbers $t_1,\ldots,t_{2n}\in(0,\delta/2)$, and move every left endpoint to the left, and every right endpoint to the right, by the number assigned to it. Every interval only grows, so intersecting intervals still intersect. If $I_u\cap I_v=\emptyset$, say $r(u)<\ell(v)$, then $\ell(v)-r(u)>\delta$, and the two endpoints move towards each other by less than $\delta$ in total, so the new intervals are still disjoint. Two endpoints with different original values remain distinct since each one moves by less than $\delta/2$; two endpoints with the same original value become distinct since they either move in the same direction by different amounts, or move in opposite directions. Finally, for closed intervals, $I_u\cap I_v\neq\emptyset$ if and only if $\ell(u)\leq r(v)$ and $\ell(v)\leq r(u)$, so replacing every endpoint by its rank among the $2n$ (now distinct) endpoints yields an interval representation of $G$ whose endpoints are exactly $1,2,\ldots,2n$.
\end{proof}
\section{Interval Ordering Property and Violating Triples}\label{sec:violating-triples}

\begin{lemma}[Ordering characterization of interval graphs]\label{lem:order}
A graph $G$ is an interval graph if and only if there exists a
total order $ \gamma : V \to [n]$
such that for all vertices $u,v,w \in V$ with $\gamma(u) < \gamma(v) < \gamma(w),$
the implication
$(u,w) \in E \;\Rightarrow\; (u,v) \in E$
holds. We say that $\gamma$ satisfies the \emph{interval ordering property}.
\end{lemma}

\begin{proof}
    Suppose there exists such a bijection $\gamma$ on vertices. For each vertex $v\in G$, let $r(v)=\max\{\gamma(u):u\in N(v)\}$. Define the interval $I_v$ as $[\gamma(v),r(v)]$. The interval is well-defined as $v \in N(v)$ and hence, $\gamma(v)\leq r(v)$ 
    
    Suppose $(x,y)\in E$ and $\gamma(x)<\gamma(y)$. Since $y\in N(x)$, $r(x)\geq\gamma(y)$. This shows $I_x\cap I_y=[\gamma(x),r(x)]\cap[\gamma(y),r(y)]\neq \emptyset.$ Suppose on the other hand, $I_x\cap I_y=[\gamma(x),r(x)]\cap [\gamma(y),r(y)]\neq \emptyset$ for some vertices $x,y\in V$. Without loss of generality, assume $\gamma(x)<\gamma(y)$. Then, for the two intervals to intersect, we must have $ r(x)\geq\gamma(y)$. That is, $r(x)=\gamma(v)\geq\gamma(y)$ for some $v\in N(x)$. If $y=v$, then $(x,y)\in E$. Otherwise, $\gamma(x)<\gamma(y)<\gamma(v)$ as $\gamma$ is injective. Hence, $(x,v)\in E$ implies $(x,y)\in E$.  Thus, $\{I_v\}_{v\in V}$ is an interval representation of $G$, which shows that it is an interval graph.

    Now suppose $G$ is an interval graph. Let $I_v$ be the interval representation of vertex $v$ and $\ell(v),r(v)$ be the left and right endpoints of $I_v.$ We rank the vertices by sorting the left endpoints in an increasing order, and break ties arbitrarily. Such a ranking gives us a bijection $\gamma$. Suppose $\gamma(u)<\gamma(v)<\gamma(w)$ for some vertices $u,v,w$, then $\ell(u)\leq \ell(v)\leq \ell(w)$. If $(u,w)\in E$, then $\ell(v)\leq\ell(w)\leq r(u)$, implying $I_u\cap I_v\neq \emptyset$. Hence $(u,v)\in E$.
\end{proof}
\begin{corollary}\label{cor:interval-rep}
    Let $G$ be an interval graph, and let $\gamma:V\to[n]$ be a total order that satisfy the interval ordering property. Then the family of intervals $\{I_v\}_v$ where
    \[
    I_v=\left[\gamma(v),\max\{\gamma(u):u\in N(v)\}\right]
    \]
    is an interval representation of $G$.
\end{corollary}
\begin{proof}
    The claim follows directly from the proof of \Cref{lem:order}.
\end{proof}

\begin{remark}
Note that this means that all the endpoints in the interval representation are integers in $[n]$. We will henceforth assume such a representation. Furthermore, since $\gamma$ is a bijection, for any $i \in [n]$, at most one interval can have its left endpoint at $i$. 
\end{remark}

\begin{lemma}\label{lem:vio-triple}
    Suppose a graph $G$ is $\eps$-far from being an interval graph. For any total order $\gamma$ (a bijective map) on the vertex set $\gamma:V\rightarrow[n]$, there exists at least $\eps^2 n^3/4$ triples of vertices $(v,u,w)$ such that
    \[
    \gamma(v)<\gamma(u)<\gamma(w),\quad (v,w)\in E,\quad (v,u)\notin E.
    \]
    Triples that satisfy this condition are called violating triples.
\end{lemma}


\begin{proof}
    Let $\gamma$ be an arbitrary total order on $V$. Fix a vertex $v$, and consider all the vertices $u$ where $\gamma(u)>\gamma(v)$. Let a value $x$ sweep from $\gamma(v)$ to $n$, each time keeping track of the following two sets:
    \[
    \mathsf{LE}_v(x)=\{u:\gamma(v)<\gamma(u)\leq x, (u,v)\notin E\},\quad \mathsf{RN}_v(x)=\{u: \gamma(u)>x, (u,v)\in E\},
    \]
    that is, the set of non-neighbors after $v$ whose rank is at most $x$, and the set of neighbors after $v$ whose rank is more than $x$. Notice that each time $x$ increase by 1, either \[
    |\mathsf{RN}_v(x+1)|=|\mathsf{RN}_v(x)|-1 \quad\text{ and } \quad|\mathsf{LE}_v(x+1)|=|\mathsf{LE}_v(x)|,\]
    or 
    \[|\mathsf{RN}_v(x+1)|=|\mathsf{RN}_v(x)|\quad\text{ and }\quad|\mathsf{LE}_v(x+1)|=|\mathsf{LE}_v(x)|+1.
    \] 
   
    Since $|\mathsf{LE}_v(\gamma(v))|=0$, $|\mathsf{RN}_v(n)|=0$, $|\mathsf{RN}_v(x)|$ is decreasing, and $|\mathsf{LE}_v(x)|$ is increasing, there exists some $x$ where $|\mathsf{RN}_v(x)|=|\mathsf{LE}_v(x)|$. Fix such a $x$.

    Notice that for any $w\in\mathsf{RN}_v(x)$ and any $u\in\mathsf{LE}_v(x)$, the triple $(v,u,w)$ forms a violating triple. Thus, there are at least $|\mathsf{RN}_v(x)|\cdot |\mathsf{LE}_v(x)|$ many violating triples which take $v$ as the leftmost vertex.

    Now for each vertex $v\in V$, find the $x_v$ such that $|\mathsf{RN}_v(x_v)|=|\mathsf{LE}_v(x_v)|$. Define a graph $G'=(V,E')$ on the same vertex set $V$; declare an edge $(u,v)\in E'$ if and only if $\gamma(v)<\gamma(u)\leq x_v$, or $\gamma(u)<\gamma(v)\leq x_u$. We prove that $G'$ is an interval graph by showing the order $\gamma$ on $V$ satisfy the interval ordering property on $E'$. Suppose for $v,u,w\in V$, $\gamma(v)<\gamma(u)<\gamma(w)$ and $(v,w)$ is an edge in $E'$. Then $\gamma(w)\leq x_v$ by construction. Hence $\gamma(v)<\gamma(u)<\gamma(w)\leq x_v$, implying $(v,u)$ is an edge in $E'$ as well. Therefore, $G'$ is an interval graph.

    Now let us consider the number of edges that are different in $G$ against $G'$. For a pair of vertices $(v,u)$ where $\gamma(v)<\gamma(u)$, $(v,u)\in E,(v,u)\notin E'$ if and only if $u\in\mathsf{RN}_v(x_v)$; and $(v,u)\notin E,(v,u)\in E'$ if and only if $u\in\mathsf{LE}_v(x_v)$. Hence, the size of the symmetric difference between the edge sets is exactly 
    \[
    |E\Delta E'|=\sum_{v\in V} \left(|\mathsf{RN}_v(x_v)|+|\mathsf{LE}_v(x_v)|\right)=\sum_{v\in V} 2|\mathsf{RN}_v(x_v)|.
    \]
    Since $G$ is $\eps$-far from an interval graph, we must have $  |E\Delta E'|=\sum_{v\in V} 2|\mathsf{RN}_v(x_v)|\geq \eps n^2$. Moreover, recall that the number of violating triples with $v$ being the leftmost vertex is at least $|\mathsf{RN}_v(x_v)|^2$, hence the total number of violating triples equals
    \[
    \sum_{v\in V}|\mathsf{RN}_v(x_v)|^2\geq \eps^2 n^3/4
    \]
    by Cauchy–Schwarz inequality.
\end{proof}

\section{A Treatment for Near-Simplicial Vertices}\label{sec:near-simplicial-net}

\subsection{There exists a small net that covers near-simplicial vertices}
\begin{definition}[Near-simplicial vertices]
    For a graph $G=(V,E)$, define
    \[
    \overline{E}_G(v):=\{\{a,b\}\subset N_G(v): (a,b)\notin E\}, \quad V_2^{\delta}:=\{v\in V:|\overline{E}_G(v)|\leq \delta  n^2\}.
    \]
    That is, $\overline{E}_G(v)$ is exactly the set of missing edges in the neighborhood of $v$ in $G$. We write $\oE(v)$ if the graph $G$ is clear from context. A vertex is said to be $\delta$-near-simplicial if there are at most $\delta n^2$ missing edges in its neighborhood. $V_2^{\delta}$ is the set of all $\delta$-near-simplicial vertices. 
\end{definition}

In this section, we will show that we can find a small ``cover'' for most of the near-simplicial vertices, as a generalization of Proposition 2.21 in~\cite{deV}. That work introduces a pseudometric on the set of vertices, defined as the normalized symmetric difference of the neighborhoods of two vertices, and shows that a net of size $\poly(1/\rho)$ can $\rho$-cover all the simplicial vertices of an interval graph; that is, any simplicial vertex is $\rho$-close (under this pseudometric) to at least one vertex on the net. 

\begin{definition}
    For a graph $G=(V,E)$, define the pseudometric $d:V\times V\to \mathbb{R}^+$ to be
    \[
    d(u,v):=|N(u)\Delta N(v)|,
    \] and for a subset of vertices $S\subset V$,
    \[
    d(u,S):=\min\{d(u,v):v\in S\}.
    \]
\end{definition}

\begin{lemma}\label{lem:small-net-for-near-simplicial}
    Suppose $G=(V,E)$ is an interval graph, $\delta\in[0,1],$ and $\rho\in(0,1)$. Then $V_2^\delta$ can be partitioned into at most 
    \[
    \frac{9}{\rho}+\frac{6\sqrt{\delta}}{\rho^2}
    \]
    sets, each having diameter at most $\rho n$.
\end{lemma}

\begin{corollary}[Net covering the near-simplicial vertices]\label{cor:whp-small-set-covers-near-simplicial-v}
    Suppose $G=(V,E)$ is an interval graph, $\delta\in[0,1],\rho,\lambda,\eta\in(0,1)$. With probability at least $1-\eta$, a subset of vertices $S_2$ of size
    \[
    \left(\frac{9}{\rho}+\frac{6\sqrt{\delta}}{\rho^2}\right)\frac{1}{\lambda}\cdot\log\left(\frac{9}{\rho\eta}+\frac{6\sqrt{\delta}}{\rho^2\eta}\right)
    \]
    sampled uniformly at random from $V$ satisfies that all but at most $\lambda  n$ vertices in $V_2^\delta$ are at a distance at most $\rho  n$ from some vertex in $S_2\cap V_2^\delta$.
\end{corollary}

Suppose $G=(V,E)$ is an interval graph. By Fact~\ref{fact:distinct-endpoints}, $G$ has an interval representation $\{I_v\}_{v\in V}$, $I_v=[\ell(v),r(v)]$, in which the $2n$ endpoints of the $n$ intervals are pairwise distinct. \sampath{Are we saying $2n$ distinct numbers are $n$ distinct numbers? We should fix this and make it consistent. Both seem okay.} Fix such an interval representation. For an arbitrary $x\in\mathbb{R}$, let
\[
\calL(x):=\{v\in V:r(v)<x\},\quad \calR(x):=\{v\in V:\ell(v)>x\},\quad
\cut(x):=\{v\in V:x\in I_v\}
\]
be the set of intervals that lie entirely to the left of $x$, the set of intervals that lie entirely to the right of $x$, and the set of intervals that contain $x$, respectively. Note that the three sets are disjoint and their union equals $V$. For a vertex $u\in V,$ we abuse the notation and let
\[
\calL(u):=\{v\in V:r(v)<\ell(u)\},\quad \calR(u):=\{v\in V:\ell(v)>r(u)\}
\]
be the set of intervals that are entirely to the left of $u$ and the set of intervals that are entirely to the right of $u$ respectively. Note that $\calL(u),\calR(u),N(u)$ are pairwise disjoint and their union equals $V$. We denote $L(\ast)=|\calL(\ast)|$ and $R(\ast)=|\calR(\ast)|$. Thus for any $u\in V,$ $|N(u)|= n-L(u)-R(u)$. For each vertex $u$, we define its position as
\[
\pos(u) :=  n+L(u)-R(u)\in\{0,\ldots,2 n\}.
\]
This quantity equals the number of left endpoints before $r(u)$ plus the number of right endpoints before $\ell(u).$ Note that $(L(u),R(u))$ provides a natural coordinate for $u$, and $(\pos(u),|N(u)|)$ is a change of basis. We will first show in~\Cref{lem:pseudo-coord-cob} that two vertices $u,v$ close in the coordinate system defined by $(\pos(\ast),|N(\ast)|)$ are also close in terms of $d$; then we show in~\Cref{lem:N(u)-bounded} that for a fixed $\pos(u),$ $|N(u)|$ is bounded above and below.

\begin{lemma}\label{lem:pseudo-coord-cob}
    For any $u,v\in V$, 
    \[
    d(u,v)\leq \max\{|\pos(u)-\pos(v)|,\left||N(u)|-|N(v)|\right|\}.
    \]
\end{lemma}
\begin{proof}
    \begin{align*}
        N(u)\Delta N(v)=&(V\backslash (\calL(u)\cup\calR(u)))\Delta(V\backslash (\calL(v)\cup\calR(v)))\\
        =&(\calL(u)\cup\calR(u))\Delta(\calL(v)\cup\calR(v))\\
        \subseteq&(\calL(u)\Delta\calL(v))\cup(\calR(u)\Delta\calR(v)).
    \end{align*}
    Since the sets $\calL(\ast)$ are nested, $|\calL(u)\Delta\calL(v)|\leq |L(u)-L(v)|$, and similarly $|\calR(u)\Delta\calR(v)|\leq |R(u)-R(v)|$. Hence
    \begin{align*}
    d(u,v)=|N(u)\Delta N(v)|\leq& |L(u)-L(v)|+|R(u)-R(v)|\\
    \leq&\max\{|(L(u)-L(v))-(R(u)-R(v))|,\,\,|(L(u)-L(v))+(R(u)-R(v))|\}\\
    =&\max\{|\pos(u)-\pos(v)|,||N(u)|-|N(v)||\}.
    \end{align*}
\end{proof}

Suppose the $2n$ endpoints in the interval representation are $e_1<\cdots<e_{2n}$, and append $e_0=-\infty$ and $e_{2n+1}=+\infty$. For any $k\in\{0,\ldots,2n\}$, define
\[
\kappa(k):=|\cut(x)|\quad\text{for any }x\in(e_k,e_{k+1}),
\]
that is, the number of intervals that pass through the gap between $e_k$ and $e_{k+1}.$ Note that $\kappa(k)$ does not depend on the specific value of $x$ as long as $x\in (e_k,e_{k+1})$. Notice that for two consecutive gaps, the value $\kappa$ changes by exactly 1. Hence $|\kappa(k)-\kappa(k')|\leq |k-k'|$.

\begin{lemma}\label{lem:N(u)-bounded}
    For any $u\in V$,
    \[
    \kappa(\pos(u))\leq |N(u)|\leq\kappa(\pos(u))+2\sqrt{|\oE(u)|}.
    \]
\end{lemma}
\begin{proof}
    Consider the interval $I_u=[\ell(u),r(u)]$ and let $x$ be some right endpoint that is contained in $I_u$. Then, the number of endpoints that are to the left of $x$ equals
    \[
    k:=L(x)+ n-R(x).
    \]
    We let $\alpha,\beta$ denote the number of right endpoints that are in $I_u$ but to the left of $x$, and the number of left endpoints that are in $I_u$ but to the right of $x$, respectively. Therefore, we can rewrite the position of $u$ and $|N(u)|$ as
    \begin{align}\label{eq:pos-edpt-close}
        \pos(u)= n+L(u)-R(u)= n+(L(x)-\alpha)-(R(x)-\beta)=k-\alpha+\beta,
    \end{align}
    \begin{align}\label{eq:neigh-cut-close}
    |N(u)|=|\cut(x)|+\alpha+\beta.
    \end{align}
    On the other hand, $\kappa(k)=|\cut(x)|$ since $x$ is a right endpoint. Thus, from \eqref{eq:pos-edpt-close}, we derive $|\kappa(\pos(u))-\kappa(k)|\leq|\pos(u)-k|=|\alpha-\beta|$, and from \eqref{eq:neigh-cut-close}, we have $|N(u)|-\kappa(k)=|N(u)|-|\cut(x)|=\alpha+\beta$. Together we have $||N(u)|-\kappa(\pos(u))|\in[\alpha+\beta-|\alpha-\beta|,\alpha+\beta+|\alpha-\beta|]=[2\min\{\alpha,\beta\},2\max\{\alpha,\beta\}]$. We are done if we can show that there exists a right endpoint $x\in I_u$ such that $\alpha,\beta\leq \sqrt{|\oE(u)|}$.

    We prove this using a greedy argument. Consider $I_u$ and all the right endpoints that are within $I_u$, including $r(u)$. We sort these right endpoints in increasing order and obtain $\{r_1,\ldots,r_j\}$. 
    \begin{itemize}
        \item Suppose $j\leq \sqrt{|\oE(u)|}$. Then we let $x$ be $r(u)$. By definition, $\alpha\leq\sqrt{|\oE(u)|}$. Moreover, no left endpoint is both inside $I_u$ and to the right of $r(u)=x$, so $\beta=0$.
        \item Suppose $j>\sqrt{|\oE(u)|}$, and let $t:=\lfloor\sqrt{|\oE(u)|}\rfloor$, so that $j\geq t+1$. Let $x:=r_{t+1}$ be the right endpoint with rank $t+1$; then by definition $\alpha=t\leq\sqrt{|\oE(u)|}$. If $x=r(u)$, then $\beta=0$ as in the previous case, so assume $x<r(u)$. Let $I_1,\ldots,I_j$ be the intervals whose right endpoints are $r_1,\ldots,r_j$ respectively; note that $I_1,\ldots,I_{t+1}$ are different from $I_u$. Note that $\beta=|\calR(x)\backslash\calR(u)|=R(x)-R(u)$, and any interval in $\calR(x)\backslash\calR(u)$ has its left endpoint in $(x,r(u)]$, so it intersects $I_u$ and is disjoint from each of $I_1,\ldots,I_{t+1}$. Hence any vertex in $\calR(x)\backslash\calR(u)$ and any of the $t+1$ vertices whose intervals are $I_1,\ldots,I_{t+1}$ form a non-edge in the neighborhood of $u$. Thus, we must have $\beta\cdot (t+1)=|\calR(x)\backslash\calR(u)|\cdot(t+1)\leq |\oE(u)|$, which means $\beta\leq |\oE(u)|/(t+1)\leq \sqrt{|\oE(u)|}$, as $t+1>\sqrt{|\oE(u)|}$.
    \end{itemize}
\end{proof}

\begin{proof}[Proof of \Cref{lem:small-net-for-near-simplicial}] Let $h=\rho  n$ be the diameter. For each $u\in V_2^\delta$, we project the vertex to the cell defined by the two coordinates
\[
x(u)=\left\lfloor \frac{\pos(u)}{h}\right\rfloor,\quad y(u)=\left\lfloor \frac{|N(u)|-\kappa(\lceil x(u)\cdot h\rceil)}{h}\right\rfloor.
\]
We will show that two vertices that fall into the same cell have distance at most $h$ and the number of cells is bounded by $O(1/\rho+\sqrt{\delta}/\rho^2)$.

Suppose $u,v\in V_2^\delta$ are projected into the same cell. By construction, we must have $|\pos(u)-\pos(v)|<h$, and $||N(u)|-\kappa(\lceil x(u)\cdot h\rceil )-|N(v)|+\kappa(\lceil x(v)\cdot h\rceil )|=||N(u)|-|N(v)||<h$. By \Cref{lem:pseudo-coord-cob}, $d(u,v)\leq\max\{|\pos(u)-\pos(v)|,||N(u)|-|N(v)||\}<h$.

Now since $\pos(u)$, the position of $u$, is measured by a number of endpoints, $\pos(u)\in[0,2 n]$. Hence there could be at most $\lfloor 2 n/h\rfloor+1\leq 2/\rho+1\leq 3/\rho$ different $x$-coordinates for the cells. Now consider the cell that a vertex $u$ is in. Note that $0\leq \pos(u)-\lceil x(u)\cdot h\rceil\leq \pos(u)-x(u)\cdot h< h$, where the first inequality holds since $\pos(u)$ and $\lceil x(u)\cdot h\rceil$ are integers and $\pos(u)\geq x(u)\cdot h$; hence $|\kappa(\pos(u))-\kappa(\lceil x(u)\cdot h\rceil)|\leq |\pos(u)-\lceil x(u)\cdot h\rceil|< h$. On the other hand, by \Cref{lem:N(u)-bounded}, $0\leq|N(u)|-\kappa(\pos(u))\leq 2\sqrt{|\oE(u)|}\leq 2\sqrt{\delta n^2}$. Hence $-h<|N(u)|-\kappa(\lceil x(u)\cdot h\rceil)< h+2\sqrt{\delta  n^2}$. This implies that the $y$-coordinate takes values in $\{-1,0,\ldots,\lceil 2\sqrt{\delta}/\rho\rceil\}$, i.e., it can take on at most $2+\lceil 2\sqrt{\delta}/\rho\rceil\leq 3+2\sqrt{\delta}/\rho$ values. Altogether, there could be at most $(3/\rho)(3+2\sqrt{\delta}/\rho)=9/\rho + 6\sqrt{\delta}/\rho^2$ pairs of eligible $x,y$ coordinates to form the cells.
\end{proof}

\begin{proof}[Proof of Corollary~\ref{cor:whp-small-set-covers-near-simplicial-v}] 
Let $\{W_1,\ldots,W_j\}$ be the disjoint sets that cover $V_2^{\delta}$, each having diameter at most $\rho n$, as given by \Cref{lem:small-net-for-near-simplicial}. By the lemma, $j\leq 9/\rho+6\sqrt{\delta}/\rho^2$. Now consider all the sets $W_i$ of size at least $\lambda  n/j$ and call them the big sets. The remaining sets have total size at most $\lambda  n$. On the other hand, a big set is missed by $S_2$ with probability $(1-\lambda/j)^{|S_2|}\leq e^{-|S_2|\lambda/j}=\eta/j$ if $|S_2|\geq j/\lambda\cdot\log(j/\eta)$. Thus, by a union bound, with probability at least $1-\eta$, the subset $S_2$ is a $\rho n$-net for all but $\lambda n$ vertices in $V_2^{\delta}$.
     
\end{proof}

\subsection{A subroutine to make sure most near-simplicial vertices are covered by the net}
\begin{figure}
\begin{framed}
    \textbf{The $\NT$ subroutine.} Given query access to the graph $G$, the subroutine samples a set of vertices $S_2$ uniformly at random and checks whether $S_2$ approximately covers most near-simplicial vertices in $G$. The subroutine either outputs ``reject'' or returns the set $S_2$.
    
    \vspace{0.1in}
    \textbf{Input:} Hyperparameters $\delta\in(0,1/8)$, $\rho,\lambda,\eta\in(0,1)$, and query access to vertices and edges of a graph $G=(V,E)$.
    \\\textbf{Output:} ``accept'' or ``reject'', and a set $\bS_2$.

    \vspace{0.1in}
    $\NT(\delta,\rho,\lambda,\eta):$
    \begin{enumerate}
        \item Define $M_1=\frac{1}{\lambda}\log\frac{3}{\eta}, 
        M_2=\frac{3}{2\delta}\log\frac{4M_1}{\eta}$. Further define the hyperparameters $\eta'=\eta/4, \lambda'=\frac{\eta}{4M_1}$, $\delta'=8\delta$, $\rho'=\rho/4$. Let $s_2$ be the size of the net given in Corollary~\ref{cor:whp-small-set-covers-near-simplicial-v} with parameters $\delta',\rho',\lambda',\eta'$:
        \[
        \left(\frac{9}{\rho'}+\frac{6\sqrt{\delta'}}{\rho'^2}\right)\frac{1}{\lambda'}\cdot\log\left(\frac{9}{\rho'\eta'}+\frac{6\sqrt{\delta'}}{\rho'^2\eta'}\right).
        \]
        Finally, let $M_3=\frac{12}{\rho}\log\frac{4M_1s_2}{\eta}$. 
        \item\label{stp:sample-sets} Sample the following sets of vertices uniformly at random: a net $\bS_2=\{\bv_1,\ldots,\bv_{s_2}\}\subset V,$ a set of candidates used for testing the coverage $\bB=\{\bb_1,\ldots,\bb_{M_1}\}\subset V,$ a set of pairs used for classifying near-simplicial vertices $\bP=\{(\bu_1,\bw_1),\ldots,(\bu_{M_2},\bw_{M_2})\}\subset V\times V$, and a set of vertices used for measuring the symmetric difference between neighborhoods $\bQ=\{\bz_1,\ldots,\bz_{M_3}\}\subset V.$
        \item For each candidate $\bb_i\in\bB$, we say it is \textit{close} (to simplicial) if at most $4\delta M_2$ pairs in $\bP$ are ``witnesses'' of $\bb_i$. A pair of vertices $(x,y)$ is a witness of $\bb_i$ iff $(x,y)\notin E$ and $x,y\in N(\bb_i).$
        \item For a \textit{close} candidate $\bb$, if $|\bQ\cap (N(\bv)\Delta N(\bb))|>\rho M_3/2$ for all $\bv\in \bS_2$, we mark candidate $\bb$ as \textit{exposed} and output ``reject''.
        \item If none of the \textit{close} candidates is exposed, return ``accept'' and the set $\bS_2$.
    \end{enumerate}
\end{framed}
\caption{The $\NT$ subroutine.}
    \label{alg:net-test}
\end{figure}

\begin{lemma}\label{lem:net-test-alg}
    Let $\delta\in(0,1/8),\rho,\lambda,\eta\in(0,1)$. The algorithm $\NT$ samples \[
    O\left(\left(\frac{1}{\rho}+\frac{\sqrt{\delta}}{\rho^2}\right)\frac{1}{\eta\lambda}\log\left(\frac{1}{\eta}\right)\log\left(\frac{1}{\rho\eta}+\frac{\sqrt{\delta}}{\rho^2\eta}\right)+\frac{1}{\delta}\log\left(\frac{\log(3/\eta)}{\eta\lambda}\right)\right)
    \] vertices and has the following guarantees:
    \begin{enumerate}
        \item Completeness. If a graph $G$ is an interval graph, then $\NT$ outputs ``accept'' with probability at least $1-\eta$.
        \item Conditional-soundness. Suppose $G$ is a graph. Suppose the sample $\bS_2$ in Step (\ref{stp:sample-sets}) of the $\NT$ algorithm satisfies
        \[
        |\{v\in V_2^\delta:d(v,\bS_2)>\rho n\}|>\lambda n,
        \]
        i.e., more than a $\lambda$ fraction of the vertices are $\delta$-near-simplicial and not within distance $\rho n$ of the net $\bS_2$, then $\NT$ outputs ``reject'' with probability at least $1-\eta$.
    \end{enumerate}
\end{lemma}
\begin{proof}
    \textit{Completeness.} By Corollary~\ref{cor:whp-small-set-covers-near-simplicial-v}, with probability at least $1-\eta'=1-\eta/4$, all but at most $\lambda' n$ of the $\delta'$-near-simplicial vertices are $\rho' n$-close to some vertex in the set $\bS_2$. Let $\calU$ be the set of vertices in $V_2^{\delta'}$ that are not $\rho' n$-close to any vertex in $\bS_2$. Suppose we are at the stage of sampling one candidate $\bb$ of $\bB$.  
    \begin{enumerate}
        \item If $\bb\in\calU$, it is sampled with probability at most $\lambda'=\eta/(4M_1)$.
        \item If $\bb\notin V_2^{\delta'}$, then a random pair of vertices $(\bx,\by)$ is a witness of $\bb$ with probability at least $\delta'=8\delta$. By Chernoff bound, $\Pr(|\text{witness of }\bb\text{ in }\bP|\leq4\delta M_2)\leq \exp(-\delta\cdot M_2)\leq \eta/(4M_1).$
        \item If $\bb\in V_2^{\delta'}\backslash\calU$, then there exists a vertex $\bv\in \bS_2$ such that $d(\bb,\bv)\leq \rho' n=\rho n/4$. $\bb$ is marked as ``exposed'' only if more than $\rho M_3/2$ of the vertices sampled in $\bQ$ lie in $N(\bv)\Delta N(\bb)$, a set of size at most $\rho n/4$. Again by Chernoff bound, $\Pr(|\bQ\cap(N(\bv)\Delta N(\bb))|>\rho M_3/2)\leq \exp(-M_3\rho/12)=\eta/(4M_1s_2)\leq \eta/(4M_1)$.
    \end{enumerate}
    By a union bound over the $M_1$ vertices in $\bB$ and the event that $\bS_2$ approximately covers most of $V_2^{\delta'},$ with probability at most $\eta/4+\eta/4+\eta/4+\eta/4=\eta$ the algorithm $\NT$ outputs ``reject''.

    \textit{Conditional-soundness.} Suppose $G$ is a graph and there exist at least $\lambda n$ vertices in $V_2^\delta$ that are $\rho n$-far from $\bS_2$.
    \begin{enumerate}
        \item With probability at most $(1-\lambda)^{M_1}\leq\frac{\eta}{3}$, the candidate sample $\bB$ does not capture any vertex in $V_2^\delta$ that is $\rho n$-far from $\bS_2$.
        \item Suppose the above event does not happen and $\bb$ is a vertex in $V_2^\delta$ that is $\rho n$-far from $\bS_2$. Then since $|\oE(\bb)|\leq \delta n^2,$ a random pair of vertices is a witness of $\bb$ with probability at most $2\delta$, so by Chernoff bound $\Pr(|\text{witness of }\bb\text{ in }\bP|>4\delta M_2)\leq \exp(-2\delta M_2/3)=\eta/(4M_1)\leq\eta/3$. That is, with probability at least $1-\eta/3$, $\bb$ is considered a ``close'' vertex.
        \item Continuing from the last step, suppose $\bb$ is considered to be ``close''. Since $d(\bb,\bv)>\rho n$ for any $\bv\in \bS_2$, we must have $\Pr(|\bQ\cap(N(\bv)\Delta N(\bb))|\leq\rho M_3/2)\leq\exp(-\rho M_3/8)=\exp(3/2\cdot\log(\eta/4M_1s_2))\leq\eta/(4M_1s_2).$ By a union bound, $|\bQ\cap(N(\bv)\Delta N(\bb))|\leq\rho M_3/2$ for at least one $\bv\in\bS_2$ with probability at most $\eta/(4M_1)\leq\eta/3$.
    \end{enumerate}
    By a union bound, with probability at least $1-\eta$, the algorithm $\NT$ outputs ``reject''.
\end{proof}
\section{The Bucket Partition and Violation Types}\label{sec:bucket}
\begin{definition}[Vertex order induced by maximal clique order]\label{def:vertex-order-from-clique-order}
    Suppose $S\subset V$ is a subset of vertices and $\MC(S)$ is the set of maximal cliques in $G[S]$. Suppose $\pi:\MC(S)\rightarrow [\,|\MC(S)|\,]$ is a (bijective) maximal clique ordering of $\MC(S)$. Define the weak order $\gamma:S\rightarrow[\,|\MC(S)|\,]$ on $S$ as follows: 
    \[\gamma(v)=\max_{C\in\MC(S)}\{\pi(C):v\in C\}.
    \]
    Call $\gamma$ the vertex order induced by $\pi$. Similarly, define another weak order $\alpha:S\to[\,|\MC(S)|\,]$ on $S$ as follows:
    \[
    \alpha(v)=\min_{C\in\MC(S)}\{\pi(C):v\in C\}.
    \]
    Call $\alpha$ the left vertex order induced by $\pi$.
\end{definition}

In this section, we assume $G=(V,E)$ is a graph and fix a subset of vertices $S\subset V$, which we call the ``skeleton''. Moreover, fix $\pi$ to be a maximal clique ordering of the set of maximal cliques $\MC(S)=\{C_1,\ldots,C_k\}$. Fix $\gamma:S\to[\,|\MC(S)|\,]$ to be the vertex order induced by $\pi$ and $\alpha$ to be the left vertex order induced by $\pi$. 

\begin{figure}
    \centering

\pgfplotsset{compat=1.18}

\pgfplotstableread[col sep=comma]{
name,l,r
v_1,0,8
v_2,2,9
v_3,1,12
v_4,3,15
v_5,6,15
v_6,19,20
v_7,11,21
v_8,13,25
v_9,22,26
v_{10},13,28
v_{11},16,30
v_{12},18,31
v_{13},14,31
v_{14},27,34
v_{15},32,38
v_{16},37,45
v_{17},44,45
v_{18},29,46
v_{19},39,48
v_{20},42,48
}\intervals

\pgfplotstablesort[sort key=r]{\sorted}{\intervals}
\pgfplotstablegetrowsof{\sorted}
\pgfmathtruncatemacro{\N}{\pgfplotsretval}
\pgfmathtruncatemacro{\lastrow}{\N-1}

\pgfplotstablegetelem{0}{l}\of{\sorted}\xdef\xmin{\pgfplotsretval}
\pgfplotstablegetelem{0}{r}\of{\sorted}\xdef\xmax{\pgfplotsretval}
\foreach \row in {0,...,\lastrow}{%
  \pgfplotstablegetelem{\row}{l}\of{\sorted}%
  \pgfmathparse{min(\xmin,\pgfplotsretval)}\xdef\xmin{\pgfmathresult}%
  \pgfplotstablegetelem{\row}{r}\of{\sorted}%
  \pgfmathparse{max(\xmax,\pgfplotsretval)}\xdef\xmax{\pgfmathresult}%
}
\pgfmathtruncatemacro{\xa}{floor(\xmin)}
\pgfmathtruncatemacro{\xb}{ceil(\xmax)}
\pgfmathtruncatemacro{\la}{4*ceil(\xa/4)}  
\pgfmathtruncatemacro{\lb}{\la+4}

\begin{tikzpicture}[
    x=0.32cm, y=-0.42cm,   
    seg/.style={line width=1.6pt, blue!65!black, line cap=round},
    dot/.style={circle, fill=blue!65!black, inner sep=0pt, minimum size=4.4pt}]

  \fill[orange!15] (6,0.4) rectangle (8,\N+0.6);
  \fill[orange!15] (11,0.4) rectangle (12,\N+0.6);
  \fill[orange!15] (14,0.4) rectangle (15,\N+0.6);
  \fill[orange!15] (19,0.4) rectangle (20,\N+0.6);
  \fill[orange!15] (22,0.4) rectangle (25,\N+0.6);
  \fill[orange!15] (27,0.4) rectangle (28,\N+0.6);
  \fill[orange!15] (29,0.4) rectangle (30,\N+0.6);
  \fill[orange!15] (32,0.4) rectangle (34,\N+0.6);
  \fill[orange!15] (37,0.4) rectangle (38,\N+0.6);
  \fill[orange!15] (44,0.4) rectangle (45,\N+0.6);
  \foreach \a/\b/\name in {
  6/8/$Z_1$, 
  11/12/$Z_2$, 
  14/15/$Z_3$,
  19/20/$Z_4$,
  22/25/$Z_5$,
  27/28/$Z_6$,
  29/30/$Z_7$,
  32/34/$Z_8$,
  37/38/$Z_9$,
  44/45/$Z_{10}$}{
    \node[anchor=base, font=\small] at ({(\a+\b)/2},-0.2) {\name};
  }
  
  \foreach \x in {\xa,...,\xb}
    \draw[gray!30] (\x,0.4) -- (\x,\N+0.6);

  \foreach \i in {1,...,\N}{
    \pgfmathtruncatemacro{\row}{\i-1}
    \pgfplotstablegetelem{\row}{l}\of{\sorted}\let\lo\pgfplotsretval
    \pgfplotstablegetelem{\row}{r}\of{\sorted}\let\hi\pgfplotsretval
    \pgfplotstablegetelem{\row}{name}\of{\sorted}\let\nm\pgfplotsretval
    \draw[seg] (\lo,\i) -- (\hi,\i);
    \node[dot] at (\lo,\i) {};
    \node[dot] at (\hi,\i) {};
    \node[anchor=west, font=\small] at (\hi+0.2,\i) {$\nm$};
  }

  \draw[->] (\xa-0.4,\N+1) -- (\xb+0.7,\N+1);
  \foreach \x in {\xa,...,\xb}            
    \draw (\x,\N+0.9) -- (\x,\N+1.1);
  \foreach \x in {\la,\lb,...,\xb}{        
    \draw (\x,\N+0.8) -- (\x,\N+1.2);
    \node[below, font=\scriptsize] at (\x,\N+1.2) {\x};
  }
\end{tikzpicture}
    \caption{An example of a skeleton $S$ and the pairwise disjoint intervals $Z_1,\ldots,Z_k$. Each $Z_i$ corresponds to a maximal clique in $S$.}
    \label{fig:skeleton-intervals}
\end{figure}
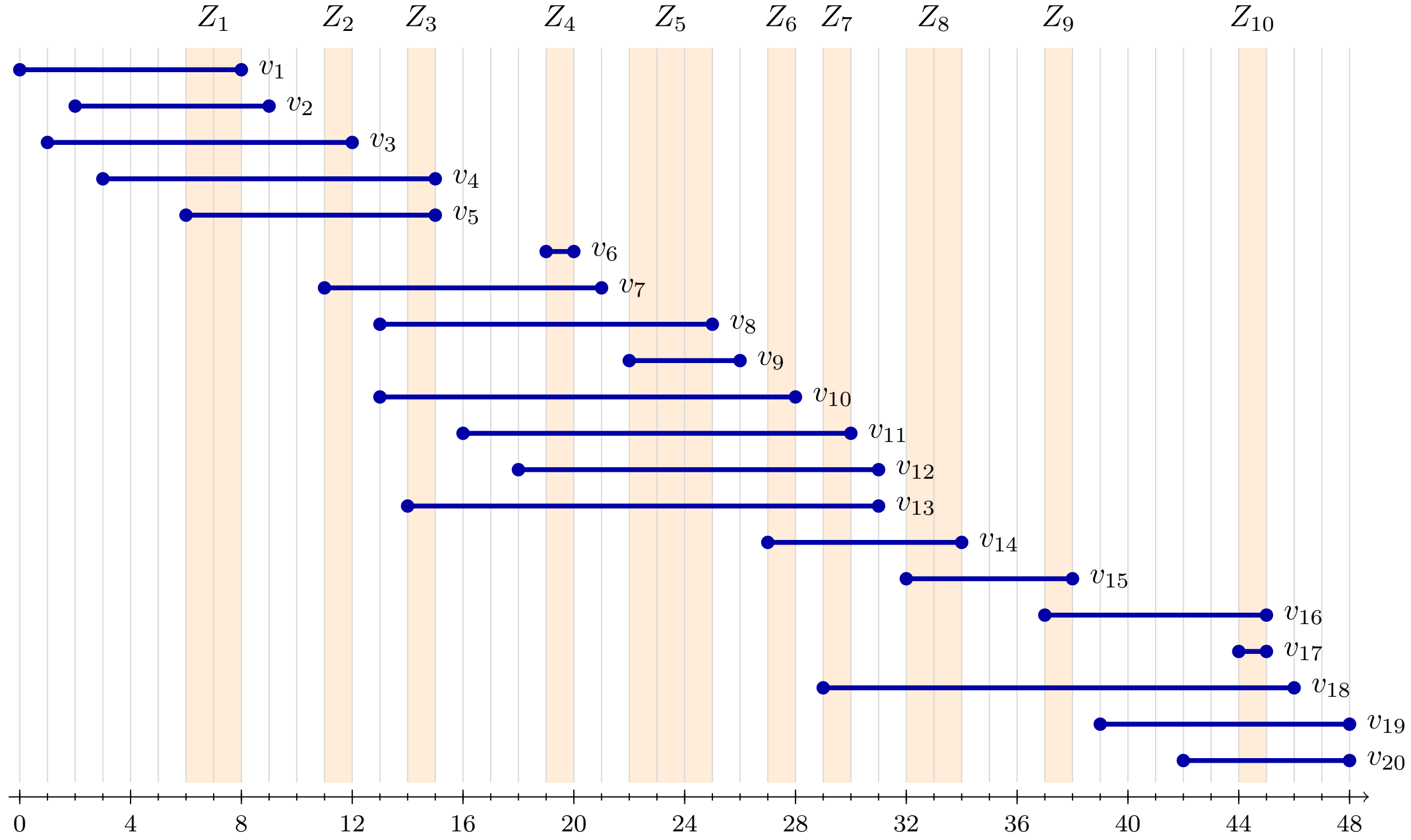

Suppose $\{I_v\}_{v\in S}$ is an interval representation of $G[S]$, such that $\pi$ is the order of the maximal cliques. Let $Z_C=\cap_{v\in C}I_v$ for each maximal clique $C\in\MC(S)$. We abbreviate $Z_i=Z_{C_i}$ where $C_i$ is the maximal clique whose order is $\pi(C_i)=i$. Notice that for an interval $I_v$, $I_v\cap Z_C$ is non-empty if and only if $v\in C$. Furthermore, $Z_{C}$ and $Z_{C'}$ are disjoint for $C\neq C'$ as there must be two vertices $v\in C\backslash C',v'\in C'\backslash C,(v,v')\notin E$. Therefore, the intervals $Z_1,\ldots,Z_k$ are pairwise disjoint and follow the same order as the maximal clique ordering $\pi$ (see \Cref{fig:skeleton-intervals} for an example).

\begin{definition}
    Let $S\subset U\subset V$. An interval representation $\{I_v\}_{v\in U}$ of $G[U]$ \emph{extends} $\pi=(C_1,\dots,C_k),C_i\in\MC(S)$ if $Z_{C_1},\ldots,Z_{C_k}$ lie in this order from left to right under $\{I_v\}_{v\in U}$.
\end{definition}

Next, using the skeleton, we define the following subset of vertices:
\[
\vfs :=\{v\in V\backslash S:\exists\{u,w\}\in\oE(v),u,w\in S\}.
\]
That is, $\vfs$ contains all vertices $v$ not in the skeleton such that $N_S(v)$ is non-empty and also not a clique.
\begin{definition}[Bucket partition]\label{def:bucket}
    For $v\in S\cup\vfs$, let 
    \[
    \beta(v):=\min\{\gamma(u):u\in N_S(v)\}.
    \]
    The function $\beta$ partitions $\vfs$ into equivalence classes, which we call \emph{buckets}; we denote the $i^{th}$ bucket by
    \[
    \bkt_i=\{v\in\vfs:\beta(v)=i\}.
    \]
    We say a vertex $v\in\bkt_i$ is \emph{full} if $\{u\in S:\gamma(u)=i\}\subset N(v)$, and $v$ is \emph{partial} otherwise. Accordingly, we define two \emph{groups} for each $i$:
    \[
    F_i:=\{v\in\bkt_i:v\text{ is full}\}\cup\{u\in S:\beta(u)=i\},\quad P_i:=\{v\in\bkt_i:v\text{ is partial}\}.
    \]
    Note that the full groups and the partial groups partition the set $S\cup\vfs$, and we order these groups as $F_1,P_1,F_2,P_2,\ldots,F_k,P_k$.
    For $v\in S\cup\vfs$, we let $\order(v)$ denote the position of the group of $v$ in this order, and define
    \[
    D(v):=\{u\in S\cup\vfs:\order(u)<\order(v),(u,v)\in E\}
    \]
    to be the \emph{down-neighborhood} of $v$.
\end{definition}

\begin{lemma}\label{lem:left-right-epts-regions}
    Suppose $U\supset S$ and an interval representation $\{I_v\}_{v\in U}$ extends $\pi$. Suppose $x\in U\cap\bkt_i$. Then 
    \[
    \max\{r(v):v\in S,\gamma(v)=i-1\}<\ell(x)\leq \max\{r(v):v\in S,\gamma(v)=i\}<r(x).
    \]
    For $i=1$, define $\max\{r(v):v\in S,\gamma(v)=i-1\}=-\infty$. Moreover, $\ell(x)\leq \max Z_i$ if $x$ is full, and $\ell(x)>\max Z_i$ if $x$ is partial. Furthermore, if $x\in S$ with $\beta(x)=i$, then $\max\{r(v):v\in S,\gamma(v)=i-1\}<\ell(x)\leq\max Z_i\leq\max\{r(v):v\in S,\gamma(v)=i\}$.
\end{lemma}
\begin{proof}
    Let $a\in N_S(x)$ with $\gamma(a)=i$. Then $\ell(x)\leq r(a)\leq\max\{r(v):v\in S,\gamma(v)=i\}$. 
    
    Since $x\in\bkt_i\subset\vfs$, $N_S(x)$ is not a clique. Hence there exist $b,b'\in N_S(x)$ such that $(b,b')\notin E$. Without loss of generality, assume $I_{b'}$ is to the right of $I_b$. Hence $\ell(x)\leq r(b)<\ell(b')\leq r(x)$. Moreover, $\alpha(b')>\gamma(b)\geq i$. Let $u$ be the vertex that achieves the maximum $\{r(v):v\in S,\gamma(v)=i\}$. Since $\alpha(b')>i$, the first clique $b'$ is contained in has an order greater than the last clique $u$ is contained in, and thus $\ell(b')>r(u)$. Thus $r(x)\geq\ell(b')>r(u)=\max\{r(v):v\in S,\gamma(v)=i\}$.

    Let $w$ be the vertex that achieves the maximum $\max\{r(v):v\in S,\gamma(v)=i-1\}$. As $\beta(x)=i$ and $\gamma(w)<\beta(x),$ we must have $w\notin N(x)$, so $I_w$ and $I_x$ are disjoint. Since 
    \begin{align*}
    r(x)>&\max\{r(v):v\in S,\gamma(v)=i\}\\
    \geq& \max Z_{i}\tag{for all $v\in C_i$, $Z_i\subset I_v=[\ell(v),r(v)]$}\\
    \geq&\min Z_i\\
    >&\max\{r(v):v\in S,\gamma(v)=i-1\}\tag{for all $v$ where $\gamma(v)=i-1$, $v\notin C_i$ and hence $I_v\cap Z_i=\emptyset$; $I_v$ lies to the left of $Z_i$}\\
    =& r(w),
    \end{align*}
    $I_x$ must lie to the right of $I_w$. Thus $\ell(x)>r(w)=\max\{r(v):v\in S,\gamma(v)=i-1\}$.

    Note that $\max Z_i=\min\{r(v):v\in C_i\}$; let $a$ be the vertex that achieves the minimum. Then, if $\gamma(a)>i$, then $a\in C_{i+1}$, which means $r(a)\geq\max Z_{i+1}>\max Z_i$, a contradiction. Thus $\gamma(a)=i$. If $x$ is full, then $(x,a)\in E$ and hence $\ell(x)\leq r(a)=\max Z_i$. If $x$ is partial, pick $a'$ such that $\gamma(a')=i,a'\in S\backslash N_S(x)$. The intervals $I_x$ and $I_{a'}$ are disjoint, and $r(x)>\max\{r(v):v\in S,\gamma(v)=i\}\geq r(a'),$ hence $I_x$ is to the right of $I_{a'}$, and we must have $\ell(x)>r(a')\geq\max Z_i$.

    Finally, suppose $x\in S$ with $\beta(x)=i$. If $x\in C$ for some $C\in\MC(S)$ with $\pi(C)<i$, then $C$ contains a vertex $z$ with $\gamma(z)=\pi(C)$ (e.g., a vertex of $C$ that is not in the next maximal clique under $\pi$, which exists by maximality), and $z\in N_S(x)$, so $\beta(x)\leq\pi(C)<i$, a contradiction. On the other hand, $x$ is adjacent to some $z'\in S$ with $\gamma(z')=i$, so $x$ lies in a maximal clique $C$ with $\pi(C)\leq\gamma(z')=i$. Hence $x\in C_i$, so $Z_i\subset I_x$ and $\ell(x)\leq\max Z_i=r(a)\leq\max\{r(v):v\in S,\gamma(v)=i\}$. Moreover, for any $w\in S$ with $\gamma(w)=i-1$, the vertices $x$ and $w$ share no maximal clique, so $I_x\cap I_w=\emptyset$; since $w\notin C_i$, $I_w$ lies to the left of $Z_i\subset I_x$, and thus $\ell(x)>r(w)$.
\end{proof}

\begin{lemma}\label{lem:group-clique-and-down-neighborhood-nesting}
    Suppose $U\supset S$ and an interval representation $\{I_v\}_{v\in U}$ extends $\pi$. Then for each group $F_i$ or $P_i$, $i\in[\,|\MC(S)|\,]$, the vertices of the group that lie in $U$ form a clique in $G[U]$. Moreover, for two vertices $u,v\in U$ in the same group, if $\ell(u)<\ell(v)$, then $D(v)\cap U\subset D(u)$.
\end{lemma}
\begin{proof}
    Consider a full group $F_i$. Let $x=\min\{r(w):w\in S,\gamma(w)=i\}$ and fix $w$ to be the vertex that achieves this minimum. We will show that for every vertex in $F_i$, its interval contains $x$. By construction, $F_i:=\{v\in\bkt_i:v\text{ is full}\}\cup\{u\in S:\beta(u)=i\}$. 
    \begin{itemize}
        \item 
    Suppose $u\in S$ and $\beta(u)=\min\{\gamma(z):z\in N_S(u)\}=i$. That is, $u$ is adjacent to some vertex $z\in S$, and the last maximal clique in $\MC(S)$ (under the ordering $\pi$) that contains $z$ is the $i^{th}$ maximal clique. Hence $u$ is contained in some maximal clique of rank at most $i$ under $\pi$. Suppose $u$ is contained in some maximal clique $C$ such that $\pi(C)<i$. Then there exists some vertex $z'\in C$ such that $\gamma(z')=\pi(C)$ by the maximality of $C$. In consequence, $\beta(u)\leq \gamma(z')=\pi(C)<i$, a contradiction. Thus, $u$ is contained in the $i^{th}$ maximal clique $C_i$ under the order $\pi$. Thus, $\ell(u)\leq r(w)$ for all $w\in C_i$. As a consequence, $\ell(u)\leq x=\min\{r(w):w\in S,\gamma(w)=i\}$. We now show that $r(u)\geq x$. If $C_i$ is the only maximal clique in $\MC(S)$ that contains $u$, then $\gamma(u)=i$ and hence $r(u)\geq x$. Thus suppose $u$ is contained in some other maximal clique $C$ such that $\pi(C)\neq i$; by the above argument, $\pi(C)>i$. This implies that there exists $z''\in C$ such that $z''\in N_S(u)$, $z''\notin C_i$, and $\gamma(z'')\geq \pi(C)>i$. The fact that $z''\notin C_i$ means $z''$ is not adjacent to some vertex $v\in C_i$, and hence $\ell(z'')>r(v).$ Since $(u,z'')\in E$, $r(u)\geq\ell(z'')>r(v)\geq \min\{r(w):w\in S,\gamma(w)=i\}$.
    \item Suppose $u\in \bkt_i$ and $u$ is full. By definition, $\{v\in S:\gamma(v)=i\}\subset N(u)$. In particular, $w\in N(u).$ Since $u\in\bkt_i\subset\vfs$, $N_S(u)$ is not a clique. Suppose $w$ is adjacent to every vertex in $N_S(u)$. Then there exist two vertices $w_1,w_2\in N_S(u)\cap N(w)$ such that $(w_1,w_2)\notin E$. We then must have $\{w,w_1\}\subset C'\in\MC(S)$ and $\{w,w_2\}\subset C''\in \MC(S)$ with $C'\neq C''$. Without loss of generality, assume $\pi(C')<\pi(C'')$. Since $w_1\notin C''$ and $\pi$ is a maximal clique ordering, $\gamma(w_1)<\pi(C'')\leq\gamma(w)=i$. However, this contradicts the fact that $u\in\bkt_i$, i.e. $\beta(u)=\min\{\gamma(z):z\in N_S(u)\}=i$. Thus, there exists a vertex $w_3\in N_S(u)$ such that $(w,w_3)\notin E$. By a similar argument as above, we could show that the interval $I_{w_3}$ must appear to the right of $I_w$, since otherwise $w_3$ is in a maximal clique whose order is smaller than $i$, and $u$ would be placed in a bucket of smaller order. Hence $r(u)\geq \ell(w_3)>r(w)$. Together with the fact that $(u,w)\in E$, we must have $\ell(u)\leq r(w)<r(u)$ and thus $I_u$ contains $r(w)=x$.
    \end{itemize}

    Consider a partial group $P_i$. Let $x=\max\{r(w):w\in S,\gamma(w)=i\}$; fix $w$ to be the vertex that achieves this maximum. We will show that for every vertex in $P_i$, its interval contains $x$. Suppose $u\in P_i$. We are done if we can show that $\ell(u)\leq r(w)$ and $r(u)\geq r(w)$.
    
    \begin{itemize}
        \item [$\ell(u)\leq r(w)$.] Since $u\in\bkt_i,$ there exists some $w'\in N_S(u),\gamma(w')=i$. Hence $\ell(u)\leq r(w')\leq r(w)$.
        \item [$r(u)\geq r(w)$.] Since $u$ is in $\vfs$, $N_S(u)$ is not a clique. If $w$ is adjacent to every vertex in $N_S(u),$ then there exist $w_1,w_2\in N_S(u)\cap N(w)$, $(w_1,w_2)\notin E$. Similar to the previous argument, $w_1$ and $w_2$ are contained in two different maximal cliques $C',C''$ with $w_1\notin C''$, $w_2\notin C'$, and $w\in C'\cap C''$. Hence either $\gamma(w_1)<\pi(C'')$ or $\gamma(w_2)<\pi(C')$. On the other hand, $\gamma(w)\geq \max\{\pi(C'),\pi(C'')\},$ hence $\gamma(w)>\min\{\gamma(w_1),\gamma(w_2)\}$, but then $u$ would be assigned to a bucket of order at most $\min\{\gamma(w_1),\gamma(w_2)\}$, a contradiction. Hence, there exists $w_3\in N_S(u)$ such that $(w_3,w)\notin E$. With the same argument as before, $I_{w_3}$ must appear to the right of $I_w$, and hence $r(u)\geq\ell(w_3)>r(w)$.
    \end{itemize} 

    Now suppose $u,v$ are in the same group. Let $a\in D(v)\cap U$. We have $\order(a)<\order(u)=\order(v).$ Suppose $a\in F_i\cup P_i$ and $u\in F_j\cup P_j$. If $i<j$, then by \Cref{lem:left-right-epts-regions}, $\ell(a)\leq\max\{r(z):z\in S,\gamma(z)=i\}\leq\max\{r(z):z\in S,\gamma(z)=j-1\}<\ell(u)$, where the middle inequality holds since $\max\{r(z):z\in S,\gamma(z)=i'\}$ is increasing in $i'$ (every $z\in S$ with $\gamma(z)=i'$ satisfies $r(z)<\min Z_{i'+1}\leq r(z')$ for every $z'\in S$ with $\gamma(z')=i'+1$). If $i=j$, since $\order(a)<\order(u),$ we must have $a\in F_i$ and $u\in P_i$; by \Cref{lem:left-right-epts-regions}, $\ell(a)\leq\max Z_i<\ell(u)$. Similarly, $\ell(a)<\ell(v)$. Together with the assumption, we have $\ell(a)<\ell(u)<\ell(v)$. Since $a\in D(v)$, $(a,v)\in E$, and by the interval ordering property, $(a,u)\in E$. Thus $a\in D(u)$.
\end{proof}

\begin{definition}[Types of obstructions]\label{def:obstructions}
    Suppose $S\subset U\subset V$. An obstruction in $U$ against $(S,\pi)$ can be one of the following:
    \begin{itemize}
        \item \emph{\textbf{Missing edge.}} $u,v\in U$ in the same group but $(u,v)\notin E$.
        \item \emph{\textbf{Three-group obstruction.}} $u,v,w$ in three different groups with $\order(u)<\order(v)<\order(w)$, $(u,w)\in E$ but $(u,v)\notin E$.
        \item \emph{\textbf{Crossing obstruction.}} $v,u\in U$ in the same group with $x,y\in U$, $x\in D(v)\backslash D(u),y\in D(u)\backslash D(v)$.
    \end{itemize}
\end{definition}

Note that the function $\order$ and the group memberships are determined by $\pi$, the maximal clique ordering of $\MC(S)$. We show below that an obstruction in $U$ against $(S,\pi)$ implies that the current maximal clique ordering $\pi$ on $S$ cannot be extended to the entire graph $G$.

\begin{lemma}\label{lem:interval-graph-cannot-contain-obstructions}
    Suppose $S\subset U\subset V$. If $U$ contains an obstruction, then there is no interval representation of $G[U']$ that extends $\pi$, for any $U'\supset U$.
\end{lemma}
\begin{proof}
    We will show that an obstruction implies that no interval representation of $G[U]$ extends $\pi$, and the claim follows. A missing edge contradicts \Cref{lem:group-clique-and-down-neighborhood-nesting}, which states that each group in $U$ defined by $(S,\pi)$ must be a clique in $G[U]$.

    By the same argument as in \Cref{lem:group-clique-and-down-neighborhood-nesting}, $\order(u)<\order(v)<\order(w)$ implies that $\ell(u)<\ell(v)<\ell(w)$. But then a three-group obstruction violates the interval ordering property.

    Suppose we have a crossing obstruction formed by $(x,y,v,u)$ as stated. Without loss of generality, suppose $\ell(u)\leq\ell(v)$. If $\ell(u)<\ell(v)$, by \Cref{lem:group-clique-and-down-neighborhood-nesting}, $D(v)\cap U\subset D(u)$, so $x$ cannot exist. If $\ell(u)=\ell(v)$, since $x\in D(v)$, $\order(x)<\order(v)$ and hence $\ell(x)<\ell(v)$. Since $(x,v)\in E$, we must then have $r(x)\geq\ell(v)$. But this implies $\ell(x)<\ell(v)=\ell(u)\leq r(x)$, and hence $I_u\cap I_x\neq\emptyset$, i.e. $(u,x)\in E$. This contradicts $x\notin D(u).$
\end{proof}
\section{Representatives for Near-Simplicial Vertices}\label{sec:rep}
In this section, we bring into the picture the remaining vertices in $V\backslash(S\cup\vfs)$. Recall that $\vfs$ contains all the vertices whose neighborhood in the skeleton $S$ is not a clique. Intuitively, $\vfs$ is almost the set of all far-from-simplicial vertices in $V$. On the other hand, Section~\ref{sec:near-simplicial-net} shows that there exists a small net that approximately covers almost all the near-simplicial vertices. In this section, we make the skeleton set $S$ large enough and show that almost all near-simplicial vertices are close to some vertices (representatives) in $S$ in terms of the neighborhood distance.

We partition the vertices into four sets: the skeleton $S$, the set $\vfs$ defined before, $Y$, and $X$. The set $Y$ consists of the vertices that have a close representative in $S$, and will be defined explicitly later.

\subsection{Blow-up graphs}
\begin{definition}[Blow-up] Let $H=G[S\cup\vfs]$. Suppose $\rep:S\cup\vfs\cup Y\to S\cup\vfs$ is a mapping such that $\rep(v)=v$ for $v\in S\cup\vfs$. The blow-up graph $H^\rep$ is the graph on $V$ in which each vertex in $X$ has no neighbor, and $u,v\in S\cup\vfs\cup Y$ are adjacent if and only if $(\rep(u),\rep(v))\in E(H)$ or $\rep(v)=\rep(u)$. For a vertex $v\in S\cup\vfs$, define the weight of $v$ to be
\[
w(v):=|\rep^{-1}(v)|,
\]
the number of vertices in $S\cup\vfs\cup Y$ whose representative is $v$. The weight of vertices not in $S\cup\vfs$ is set to 0. For a set $T\subset V$, $w(T)=\sum_{v\in T}w(v).$ Note that $w(V)= n-|X|.$
\end{definition}

Note that if $H=G[S\cup\vfs]$ is an interval graph, then $H^\rep$ is an interval graph. 
\begin{lemma}\label{lem:H-rep-violating-triples}
    Suppose $\sigma:S\cup\vfs\to[\,|S\cup\vfs|\,]$ is a total order. Let $\sigma^\rep$ be a total order on $V$ that places the vertices in $S\cup\vfs$ in the same relative order as $\sigma$, places the vertices in $\rep^{-1}(v)\backslash\{v\}$ immediately after $v$, and places all vertices in $X$ at the end. The number of violating triples in $H^\rep$ with respect to the total order $\sigma^\rep$ equals
    \[
    \sum_{(a,b,c)\text{ is violating in }H\text{ under }\sigma}w(a)w(b)w(c).
    \]
\end{lemma}
\begin{proof}
    Suppose $(x,y,z)$ is violating in $H^\rep$ under $\sigma^\rep$. Then $\sigma^\rep(x)<\sigma^\rep(y)<\sigma^\rep(z),(x,z)\in E(H^\rep),(x,y)\notin E(H^\rep)$. Thus $x,z\notin X$ as all vertices in $X$ are isolated. Since all vertices in $X$ are placed at the end of the order $\sigma^\rep$, $y\notin X$. Thus $(\rep(x),\rep(y))\notin E(H),$ and $(\rep(x),\rep(z))\in E(H)$ or $\rep(x)=\rep(z)$. Suppose $\rep(x)=\rep(z)$. Then by the construction of $\sigma^\rep$, all vertices whose representative equals $\rep(x)$ should be placed consecutively, implying $\rep(y)=\rep(x)$, but $(x,y)\notin E(H^\rep)$. Hence we must have $(\rep(x),\rep(z))\in E(H).$ If $\rep(y)=\rep(z)$, then $y,z$ should have the same neighborhood in $H^\rep$, a contradiction. Hence, $\rep(x),\rep(y),\rep(z)$ are three different vertices in $S\cup\vfs$. Moreover, we must have $\sigma(\rep(x))<\sigma(\rep(y))<\sigma(\rep(z))$, hence $(\rep(x),\rep(y),\rep(z))$ is violating in $H$ under $\sigma$.

    Conversely, a triple $(a,b,c)$ violating in $H$ under $\sigma$ generates $w(a)w(b)w(c)$ many violating triples in $H^\rep$.
\end{proof}

\subsection{Randomly finding the representatives}
Suppose $G$ is far from being an interval graph. We would like to argue that $G$ is close to $H^\rep$, and hence $H^\rep$ is also far from being an interval graph. By the previous lemma, there must be plenty of violations already in $H$. Notice that $H^\rep$ is copying the adjacency in $H$. We will make sure that each vertex $v$ and its representative in $H$ are close in terms of neighborhood distance. Hence it is cheap to modify the neighborhood $N(v)$ to be the neighborhood $N(\rep(v))$. However, it might be expensive to make all vertices that share the same representative adjacent. Hence we need to choose the representatives carefully, so that the pre-image of each representative is not too large.

\begin{definition}\label{def:random-rep}
    Suppose $\calK$ is a family of disjoint subsets of $V$, which we call ``cells'', such that the diameter of each cell $K\in\calK$ is at most $\tau$: 
    \[
    \forall u,v\in K,\quad d(u,v)=|N(u)\Delta N(v)|\leq \tau.
    \]
    Suppose $S=\{s_1,\ldots,s_m\}\subset V$. A cell $K$ is \emph{hit} if and only if $S\cap K\neq\emptyset$. For each vertex $v$ in a hit cell $K$, let its representative $\rep(v)$ in $S$ be chosen uniformly at random from $S\cap K$. 
\end{definition}
In the following, we assume that the representatives $\rep$ are chosen randomly as described in Definition~\ref{def:random-rep}.
\begin{lemma}\label{lem:bounded-chi}
    Suppose $\calK$ is a family of cells, each with diameter at most $\tau$. Suppose $\bS=\{\bs_1,\ldots,\bs_m\}$ is a set of vertices, each drawn uniformly from $V$. With $\bS$, we define $\bvfs$ as before and let $\bY\subset V\backslash(\bS\cup\bvfs)$ be the set of all vertices contained in some cell hit by $\bS$. Again, let $\bH=G[\bS\cup\bvfs]$. Suppose $\rep$ is chosen randomly as stated in Definition~\ref{def:random-rep}, and let $\bchi$ be the random variable that counts the number of unordered pairs $\{u,v\}\subset\bS\cup\bvfs\cup \bY$ on which $E(G)$ and $E(\bH^\rep)$ differ. Then
    \[
    \Ex[\bchi]\leq 2\tau n+2 n^2/|\bS|.
    \]
\end{lemma}
\begin{proof}
    We analyze the cases in which a pair of vertices contributes to $\bchi$.
    \begin{enumerate}
        \item For two vertices $\bu,\bv\in \bS\cup\bvfs$, the pair $(\bu,\bv)$ stays the same in $E(G)$ and $E(\bH^\rep)$.
        \item For a vertex $\bv\in \bS\cup\bvfs$ and a vertex $\bu\in \bY$, the pair $(\bu,\bv)$ differs in $E(G)$ and $E(\bH^\rep)$ if and only if $\bv\in N(\bu)\Delta N(\rep(\bu))$.
        \item Suppose $\bu,\bv\in \bY$, then $(\bu,\bv)$ differs in $E(G)$ and $E(\bH^\rep)$ if and only if exactly one of the pairs $(\bu,\bv)$ or $(\rep(\bu),\rep(\bv))$ is an edge in $E(G)$ and the other is a non-edge. Consider the pair $(\bv,\rep(\bu))$.
        \begin{enumerate}
            \item If $(\bv,\rep(\bu)),(\rep(\bu),\rep(\bv))$ are both in $E(G)$ or both not in $E(G)$, we have $\bv\in N(\bu)\Delta N(\rep(\bu))$.
            \item If, on the other hand, $(\bv,\rep(\bu)),(\bu,\bv)$ are both in $E(G)$ or both not in $E(G)$, we have $\rep(\bu)\in N(\bv)\Delta N(\rep(\bv))$.
        \end{enumerate}
    \end{enumerate}
    Together, we have
    \begin{align*}
    \bchi\leq&\sum_{\bu\in \bY}|N(\bu)\Delta N(\rep(\bu))|+\sum_{\bu,\bv\in\bY}\bI_{\{\rep(\bu)\in N(\bv)\Delta N(\rep(\bv))\}}\\
    \leq&\sum_{\bu\in \bY}|N(\bu)\Delta N(\rep(\bu))|+\sum_{\bu,\bv\in\bY}\bI_{\{\rep(\bu)\neq\rep(\bv),\,\rep(\bu)\in N(\bv)\Delta N(\rep(\bv))\}}+\sum_{\{\bu,\bv\}\subset\bY}\bI_{\{\rep(\bu)=\rep(\bv)\}}\\
    \leq&\,\tau n+\sum_{\bu,\bv\in\bY}\bI_{\{\rep(\bu)\neq\rep(\bv),\,\rep(\bu)\in N(\bv)\Delta N(\rep(\bv))\}}+\sum_{\{\bu,\bv\}\subset\bY}\bI_{\{\rep(\bu)=\rep(\bv)\}}\tag{$\ast$}\label{eq:bound-different-edges}
    \end{align*}
    To bound the second term of \eqref{eq:bound-different-edges}, fix $v$ and suppose $\bu\in K$, $v\in K'$. Since the vertices in $\bS$ are chosen independently uniformly at random regardless of the formation of the cells, and since $\rep(\bu)$ is chosen uniformly among the samples of $\bS$ that fall in $K$, conditioned on $\rep(\bu)$ and $\rep(v)$ being different samples, $\rep(\bu)$ is a uniformly random vertex of $K$ that is independent of $\rep(v)$. Hence the probability that $\rep(\bu)\neq\rep(v)$ and $\rep(\bu)$ is set to a vertex in $(N(v)\Delta N(\rep(v)))\cap K$ is
    \[
    \Pr_{\bS,\rep}(\rep(\bu)\neq\rep(v),\,\rep(\bu)\in N(v)\Delta N(\rep(v)))\leq\Ex_{\bS,\rep}\left[\frac{|K\cap(N(v)\Delta N(\rep(v)))|}{|K|}\right].
    \]
    Therefore, we can bound the expectation of the second term with
    \begin{align*}
        &\Ex_{\bS,\rep}\left[\sum_{\bu,\bv\in\bY}\bI_{\{\rep(\bu)\neq\rep(\bv),\,\rep(\bu)\in N(\bv)\Delta N(\rep(\bv))\}}\right]\\
        \leq&\sum_{\bv\in\bY}\sum_{K\in\calK}\sum_{\bu\in K}\Ex_{\bS,\rep}\left[\frac{|K\cap(N(v)\Delta N(\rep(v)))|}{|K|}\right]\\
        =&\sum_{\bv\in\bY}\sum_{K\in\calK}\Ex_{\bS,\rep}\left[|K\cap(N(v)\Delta N(\rep(v)))|\right]\\
        \leq&\sum_{\bv\in\bY}\Ex_{\bS,\rep}\left[|N(v)\Delta N(\rep(v))|\right]\\
        \leq&\,\tau n.
    \end{align*}
    Finally, consider the last term of \eqref{eq:bound-different-edges}, i.e., the case when two vertices from the same cell $K$ draw the same representative. The probability that $\rep(\bu)=\rep(\bv)$ is $1/|\bS\cap K|$, where $|\bS\cap K|$ is binomial with parameters $m=|\bS|,p=|K|/ n$. We then have
    \begin{align*}
        \Ex\left[1/|\bS\cap K|\left||\bS\cap K|\geq1\right.\right]=&\frac{\Ex[\bI_{\{|\bS\cap K|\geq1\}}/|\bS\cap K|]}{\Pr(|\bS\cap K|\geq1)}\\
        \leq&\frac{\Ex\left[\frac{2}{|\bS\cap K|+1}\right]}{1-(1-p)^m}\\
        =&\frac{2(1-(1-p)^{m+1})}{(m+1)p(1-(1-p)^m)}\\
        \leq&\frac{4}{(m+1)p}=\frac{4 n}{(|\bS|+1)|K|},
    \end{align*}
    and summing over all unordered pairs in $K$ and over all cells $K$, the last term of \eqref{eq:bound-different-edges} is at most $2 n^2/|\bS|$.
\end{proof}

\subsection{Cells with bounded diameter}
Recall that in Section~\ref{sec:near-simplicial-net}, the $\NT$ subroutine checks whether the set $S_2$ is a net for all but a few near-simplicial vertices in $V_2^\delta$. Suppose $S_2$ is such a net and $S$ is the skeleton as before. Here we provide a construction of cells with bounded diameter, and finally define $Y$ and $X$ explicitly.

As before, we let $V_2^\delta$ denote the set of all $\delta$-near-simplicial vertices in $V$, i.e., $V_2^\delta=\{v\in V:|\oE(v)|\leq \delta n^2\}$. Suppose $S_2$ is a subset of vertices such that 
\[
|\{v\in V_2^\delta:d(v,S_2)>\tau'\}|\leq \lambda  n.
\]
Suppose the vertices in $S_2$ are labeled as $\{v_1,\ldots,v_{|S_2|}\}$. We will construct $|S_2|$ cells $\{K_1,\ldots,K_{|S_2|}\}$ such that each vertex $v_i\in S_2$ corresponds to a cell $K_i$. For each vertex $v\in V_2^\delta$ with $d(v,S_2)\leq\tau'$, choose arbitrarily an index $i$ such that $d(v,v_i)\leq \tau'$ and assign $v$ to the cell $K_i$. The at most $\lambda n$ vertices of $V_2^\delta$ that are not close to any vertex in $S_2$ are not assigned to any cell.

\begin{lemma}\label{lem:bounded-X}
    With the family of cells $\calK$ constructed from $S_2$ as above, any two vertices in the same cell have distance at most $2\tau'$. Let $\bS=\{\bs_1,\ldots,\bs_m\}$ be a set of vertices, each drawn uniformly i.i.d.\ from $V$. With $\bS$, define $\vfs$ as before and let $\bY$ be the vertices in $V\backslash(\bS\cup \vfs)$ that are contained in some cells hit by $\bS$. Define $\bX:=V\backslash(\bS\cup \vfs\cup \bY)$. Then
    \[
    \Ex[|\bX|]\leq \lambda  n+ n\cdot\exp(-\delta(|\bS|-1))+\frac{|S_2|\cdot n}{e|\bS|}.
    \]
\end{lemma}
\begin{proof}
    Within one cell $K_i$, any two vertices $u,v\in K_i$ are, by construction, close to $v_i\in S_2$: $d(u,v_i),d(v,v_i)\leq \tau'$. Hence $d(u,v)\leq 2\tau'$.
    
    A vertex $v$ is contained in $\bX$ only in the following cases.
    \begin{enumerate}
        \item $v\in V_2^\delta$ and $v$ is not assigned to any cell. By the hypothesis, $S_2$ is a subset of vertices such that 
        $|\{v\in V_2^\delta:d(v,S_2)>\tau'\}|\leq \lambda  n$. Hence at most $\lambda n$ vertices fall into this category.
        \item $v\in V_2^\delta$, but the cell $K$ that $v$ is assigned to is not hit by $\bS$. The cell $K$ is not hit with probability $(1-|K|/ n)^{|\bS|}$, and a cell $K$ that is not hit contributes $|K|$ vertices to $\bX$. In expectation, summing over all cells,
        \[
        \sum_{i\in [\,|S_2|\,]}(1-|K_i|/ n)^{|\bS|}\cdot |K_i|\leq \sum_{i\in[\,|S_2|\,]}\exp(-|K_i|\cdot|\bS|/ n)\cdot|K_i|\leq \sum_{i\in[\,|S_2|\,]}\frac{ n}{e|\bS|}=\frac{|S_2|\cdot n}{e|\bS|}.
        \]
        \item $v\notin V_2^\delta$ and $v\notin \vfs$. By definition of $V_2^\delta$, $|\oE(v)|\geq\delta n^2$. We can pair up the vertices in $\bS$ as $(\bs_1,\bs_2),(\bs_3,\bs_4),\ldots,$ and obtain $\lfloor|\bS|/2\rfloor$ pairs. Each sampled pair has probability at least $2\delta$ of being in $\oE(v)$, and hence $\Pr_{\bS}(v\notin\vfs|v\notin V_2^\delta)\leq (1-2\delta)^{\lfloor|\bS|/2\rfloor}\leq\exp(-\delta|\bS|+\delta)$, and the expected number of vertices that fall into this category is at most $ n\cdot \exp(-\delta(|\bS|-1))$.
    \end{enumerate}
\end{proof}
\section{Detection and Main Lemma}\label{sec:main-lem}
In this section, we bound the number of obstructions we can find in a far-from-interval graph and finally provide the testing algorithm.

We will continue to make the following assumptions throughout this section. $G=(V,E)$ is a graph. $S$, the skeleton, is a subset of vertices such that $G[S]$ is an interval graph; $\pi$ is a maximal clique ordering on the maximal cliques $\MC(S)$. $\vfs$ contains all vertices in $V\backslash S$ whose neighborhood in $S$ is not a clique. Vertices in $\vfs$ are partitioned into buckets $\{\bkt_i\}$ based on their ``first'' neighbor in $S$ under $\pi$, and each bucket $\bkt_i$ is then partitioned into two groups (full and partial) $F_i$ and $P_i$.

$Y$ and $X$ follow the construction in \Cref{lem:bounded-X}; hence $Y\subset V\backslash (S\cup\vfs)$ contains vertices that are close to some vertex in $\bS$, and $X$ is the rest of the vertices. The random function $\rep:Y\to\bS$ is as defined in Definition~\ref{def:random-rep} and maps each vertex in $Y$ to a random vertex in $\bS$ that it is close to; $\rep(v)=v$ for $v\in S\cup\vfs$. The weight function $w$ measures the size of the pre-image of each vertex under $\rep$ so $w(v)=1$ for all $v\in\vfs$. $H$ is the induced graph, $G[S\cup\vfs]$. The blow-up graph $H^\rep$ assigns adjacency lists for vertices in $Y$ and $X$ based on $H$ so that $v\in Y$ behaves exactly like $\rep(v)\in S$. $\chi$ is the number of unordered pairs in $V\backslash X$ on which $E(G)$ and $E(H^\rep)$ differ.

\begin{definition}[Bad vertices]\label{def:bad-vertices}
    Recall the obstructions in Definition~\ref{def:obstructions}. A vertex $v\in V\backslash S$ is \emph{bad} if $S\cup\{v\}$ contains an obstruction. Let $\vbad$ be the set of bad vertices. We will separate the bad vertices from the rest, and define $\vfs_{\circ}=\vfs\backslash\vbad$. Let $\emiss$ be the set of missing edges among vertices in the same group in $\vfs_\circ$. Let $H_\circ$ be the induced graph $G[S\cup \vfs_\circ]$ with the addition of the edges $\emiss$. Let $G_\circ=H_\circ^\rep$ be the blow-up graph where $X\cup\vbad$ is isolated. For $v\in S\cup\vfs_\circ$, let $D_\circ(v)=D(v)\backslash\vbad$ be the down-neighborhood of $v$ with the bad vertices removed. For $u,v\in S\cup\vfs_\circ$ in the same group, define
    \[
    \cross(u,v):=\min\{w(D_\circ(u)\backslash D_\circ(v)),w(D_\circ(v)\backslash D_\circ(u))\}.
    \]
\end{definition}

\begin{claim}\label{clm:G-G0-are-close}
    Following the above definition, $H_\circ$ and $G$ agree on edges $\{u,v\}\subset \vfs_\circ\cup S$ with endpoints in two different groups. $E(G)$ and $E(G_\circ)$ differ on at most 
    \[
    (|X|+|\vbad|)\cdot n+\chi+|\emiss|
    \]
    pairs of vertices.
\end{claim}
\begin{proof}
    The first statement is straightforward, since the only pairs of vertices in $S\cup\vfs_\circ$ on which $H_\circ$ and $G$ differ are those in $\emiss$, and these lie within groups.

    By definition, $\chi$ counts the number of unordered pairs in $V\backslash X$ on which $E(G)$ and $E(H^\rep)$ differ. Hence $E(G)$ and $E(H^\rep)$ differ on at most $\chi+|X|\cdot n$ pairs. The statement follows from the fact that $H^\rep$ and $H^\rep_\circ$ differ only on the edges $\emiss$ and on pairs involving the isolated vertices $\vbad$.
\end{proof}

\begin{definition}[Forced order] Let $\sigma$ be the total order on $S\cup\vfs_\circ$ defined as follows: the vertices in $S\cup\vfs_\circ$ follow the same relative order as the groups $F_1,P_1,\ldots,F_k,P_k$ (see Definition~\ref{def:bucket}), that is, for two vertices $u,v\in S\cup\vfs_\circ$, $\order(u)<\order(v)$ implies $\sigma(u)<\sigma(v)$; within a group, the vertices are ordered by non-increasing $w(D_\circ(\ast))$, with ties broken arbitrarily. Then, let $\sigma^\rep$ be a total order on $V$ which is consistent with $\sigma$ on $S\cup \vfs_\circ$; it places the vertices in $\rep^{-1}(v)\backslash\{v\}$ immediately after $v$ for $v\in S$, and all vertices in $X\cup\vbad$ at the end.
\end{definition}

\begin{lemma}\label{lem:W3+W2}
    The number of violating triples in $G_\circ$ under $\sigma^\rep$ equals $W_3+W_2$ where
    \[
    W_3:=\sum_{\substack{(x,y,z)\text{ is a three-group}\\\text{obstruction in }S\cup\vfs_\circ}}w(x)w(y)w(z),\quad W_2:=\sum_{\substack{\{x,y\}\subset S\cup \vfs_\circ\\\text{in the same group} }}\cross(x,y)\cdot w(x)w(y).
    \]
    Hence if $G$ is $\eps$-far from interval and $(|X|+|\vbad|)\cdot n+\chi+|\emiss|\leq \eps n^2/2$, then $W_3+W_2\geq \eps^2n^3/16$.
\end{lemma}
\begin{proof}
    By \Cref{lem:H-rep-violating-triples}, the number of violating triples in $G_\circ=H_\circ^\rep$ equals $\sum w(x)w(y)w(z)$ where the summation is taken over triples $(x,y,z)$ that are violating in $H_\circ$ under $\sigma$. Hence, $\sigma(x)<\sigma(y)<\sigma(z), (x,z)\in E(H_\circ),(x,y)\notin E(H_\circ)$. Notice that $H_\circ$ is obtained from $G[S\cup\vfs_\circ]$ by adding $\emiss$, the missing edges within every group. Hence $x,y$ cannot be in the same group. 
    \begin{itemize}
        \item Suppose $y,z$ are not in the same group. Since $\sigma$ is consistent with the order of the groups (so each group is contiguous in $\sigma$), $x,y,z$ are in three different groups and $\order(x)<\order(y)<\order(z)$. By definition $x,y,z$ is a three-group obstruction. Conversely, every three-group obstruction forms a violating triple under $\sigma$.
        \item Suppose $y,z$ are in the same group. Then $x\in D_\circ(z)\backslash D_\circ(y)$. The sum of weights of all such $x$ equals $w(D_\circ(z)\backslash D_\circ(y))$. Moreover, $w(D_\circ(z)\backslash D_\circ(y))-w(D_\circ(y)\backslash D_\circ(z))=w(D_\circ(z))-w(D_\circ(y))\leq 0$ by the construction of $\sigma$: within a group, $y$ precedes $z$ only when $w(D_\circ(y))\geq w(D_\circ(z))$. Hence $\cross(y,z)=\min\{w(D_\circ(z)\backslash D_\circ(y)),w(D_\circ(y)\backslash D_\circ(z))\}=w(D_\circ(z)\backslash D_\circ(y))$ equals the sum of the weights of all $x$ that form a violating triple with $y,z$.
    \end{itemize}
    By Claim~\ref{clm:G-G0-are-close}, $G$ and $G_\circ$ differ on at most $(|X|+|\vbad|)\cdot n+\chi+|\emiss|\leq \eps n^2/2$ edges, hence $G_\circ$ is $\eps/2$-far from interval. \Cref{lem:vio-triple} then implies that there are at least $\eps^2n^3/16$ violating triples in $G_\circ$ under $\sigma^\rep$.
\end{proof}

\begin{corollary}\label{cor:dichotomy}
    Suppose $G$ is $\eps$-far from interval and $(|X|+|\vbad|)\cdot n+\chi+|\emiss|\leq \eps n^2/2$. Then at least one of the following holds:
    \begin{enumerate}
        \item At least $\eps^2n^3/64$ three-group obstructions have all three vertices in $\vfs_\circ$.
        \item For at least $\eps^2n^2/64$ pairs $\{u,v\}\subset\vfs_\circ$, $u,v$ form a three-group obstruction with some vertex $x\in S$.
        \item For at least $\eps^2n^2/192$ pairs $\{u,v\}\subset\vfs_\circ$ in the same group, $\cross(u,v)\geq\eps^2n/96$.
        \item For at least $\eps^2n/192$ vertices $u\in\vfs_\circ$, there exists some $x\in S$ in the same group such that $\cross(u,x)\geq\eps^2n/192$.
        \item For some pair $\{x,y\}\subset S$ in the same group, $|D_\circ(x)\backslash D_\circ(y)|\geq \eps^2n/48,|D_\circ(y)\backslash D_\circ(x)|\geq \eps^2n/48,$ and both sets are contained in $\vfs_\circ$.
    \end{enumerate}
\end{corollary}
\begin{proof}
    By \Cref{lem:W3+W2}, either $W_3\geq \eps^2n^3/32$ or $W_2\geq\eps^2n^3/32$.

    Suppose $W_3=\sum_{(x,y,z)\text{ is a three-group obstruction in }S\cup\vfs_\circ} w(x)w(y)w(z)\geq \eps^2n^3/32$. For such a triple $(x,y,z)$, if $x,y,z\in S$, then $S$ contains a three-group obstruction and by \Cref{lem:interval-graph-cannot-contain-obstructions}, $S$ is not an interval graph, contradicting the section's assumption. If exactly two vertices in the triple are in $S$, say $x,y$, then $S\cup\{z\}$ contains an obstruction, which means $z\in\vbad$ and cannot be in $S\cup\vfs_\circ$. Hence there could be at most one vertex in the triple that is in $S$. 
    
    As a consequence, either $\sum w(x)w(y)w(z)\geq \eps^2n^3/64$ where the summation is taken over all triples $(x,y,z)$ that are in $\vfs_\circ$, or $\sum w(x)w(y)w(z)\geq \eps^2n^3/64$ where the summation is taken over all triples $(x,y,z)$ such that exactly two vertices are in $\vfs_\circ$ and one vertex is in $S$. Suppose we are in the first case: for $x,y,z\in\vfs_\circ$, $w(x)=w(y)=w(z)=1$ and hence there must be at least $\eps^2n^3/64$ triples of vertices in $\vfs_\circ$ that form three-group obstructions, and this case corresponds to item 1. If exactly one vertex in the triple is in $S$, then the other two vertices have weight 1, and for each pair of vertices in $\vfs_\circ$, the total weight of the vertices in $S$ that form a three-group obstruction with this pair is at most $w(S)\leq n$. Hence there must be at least $\eps^2n^2/64$ pairs of vertices in $\vfs_\circ$ that form a three-group obstruction with some vertex in $S$, and this case corresponds to item 2.

    Now suppose $W_2=\sum_{\{x,y\}\subset S\cup\vfs_\circ\text{ in the same group}}\cross(x,y)\cdot w(x)w(y)\geq \eps^2n^3/32$. As before, we do a case analysis based on which of the sets $S$ and $\vfs_\circ$ contain the two vertices $x,y$. At least one of the following is true:
    \begin{itemize}
        \item $\sum_{\{x,y\}\subset \vfs_\circ\text{ in the same group}}\cross(x,y)\cdot w(x)w(y)=\sum_{\{x,y\}\subset \vfs_\circ\text{ in the same group}}\cross(x,y)\geq \eps^2n^3/96$. Note $\cross(x,y)\leq n$ and there are at most $n^2/2$ pairs of $x,y\in\vfs_\circ$ in the same group. Let $A$ be the number of pairs with $\cross(x,y)\geq \eps^2n/96$, then $A\cdot n+n^2/2\cdot \eps^2n/96\geq\eps^2n^3/96$, implying $A\geq \eps^2n^2/192$. This corresponds to item 3.
        \item $\sum_{x\in \vfs_\circ,y\in S\text{ in the same group}}\cross(x,y)\cdot w(x)w(y)=\sum_{x\in \vfs_\circ,y\in S\text{ in the same group}}\cross(x,y)\cdot w(y)\geq \eps^2n^3/96$. There must be at least $\eps^2n/192$ vertices $x$ in $\vfs_\circ$ such that there exists some $y\in S$ in the same group that $\cross(x,y)\geq \eps^2n/192,$ since otherwise, as $\cross(x,y)\leq n$ and $\sum_{y\in S}w(y)\leq n$, each of the fewer than $\eps^2n/192$ such vertices $x$ contributes at most $n^2$ to the sum, and each of the remaining at most $n$ vertices $x$ contributes less than $(\eps^2n/192)\cdot n$, so the sum is less than $(\eps^2n/192)\cdot n^2+n\cdot(\eps^2n/192)\cdot n=\eps^2n^3/96.$ This corresponds to item 4.
        \item $\sum_{\{x,y\}\subset S\text{ in the same group}}\cross(x,y)\cdot w(x)w(y)\geq \eps^2n^3/96$. Since $\sum_{\{x,y\}\subset S}w(x)w(y)\leq w(S)^2/2\leq n^2/2$, there must be at least one unordered pair $\{x,y\}\subset S$ such that $\cross(x,y)\geq \eps^2n/48$. Recall that $\cross(x,y)=\min\{w(D_\circ(x)\backslash D_\circ(y)),w(D_\circ(y)\backslash D_\circ(x))\}$. Moreover, the two sets $D_\circ(x)\backslash D_\circ(y),D_\circ(y)\backslash D_\circ(x)$ cannot contain any vertex in $S$: if, say, $s\in S\cap(D_\circ(x)\backslash D_\circ(y))$, then $D_\circ(y)\backslash D_\circ(x)$ contains no vertex $s'\in S$ (otherwise $S$ already contains the crossing obstruction $(s,s',x,y)$) and no vertex $t\in\vfs_\circ$ (otherwise $S\cup\{t\}$ contains the crossing obstruction $(s,t,x,y)$, i.e., $t\in\vbad$), so $D_\circ(y)\backslash D_\circ(x)=\emptyset$, contradicting $\cross(x,y)>0$. Hence both sets are in $\vfs_\circ$, and $w(D_\circ(x)\backslash D_\circ(y))=|D_\circ(x)\backslash D_\circ(y)|\geq \eps^2n/48$, $w(D_\circ(y)\backslash D_\circ(x))=|D_\circ(y)\backslash D_\circ(x)|\geq \eps^2n/48$. This corresponds to item 5.
    \end{itemize}
\end{proof}

\subsection{Main Lemma}
\begin{lemma}\label{lem:large-S-is-a-good-skeleton}
    Suppose $G$ is $\eps$-far from interval. Suppose $S_2\subset V$ satisfies
    \[
    |\{v\in V_2^\delta:\forall u\in S_2,d(u,v)>\eps n/1920\}|\leq \eps n/480.
    \]
    Let $\bS=\{\bs_1,\ldots,\bs_m\}$ be a set of vertices each drawn uniformly i.i.d. from $V$ where
    \[
    m\geq\max\left\{1+\frac{1}{\delta}\log\left(\frac{480}{\eps}\right), \frac{480|S_2|}{\eps}\right\}
    \]
    Partition $V\backslash \bS$ into $\vfs,\bY,\bX$ as before (see \Cref{lem:bounded-X}).
    Choose $\rep:\bY\to\bS$ randomly as in Definition~\ref{def:random-rep} and define $\bchi$ as in \Cref{lem:bounded-chi}. Then with probability at least $9/10$,
    \[
    |\bX|\leq\eps n/8,\quad \bchi\leq \eps n^2/8.
    \]
\end{lemma}
\begin{proof}
    By \Cref{lem:bounded-X}, $\Ex[|\bX|]\leq \eps n/480+n\cdot\exp(-\delta(m-1))+|S_2|\cdot n/(e\cdot m)\leq \eps n/480+\eps n/480+\eps n/480=\eps n/160$. Hence by Markov's inequality, with probability at most $1/20$, $|\bX|>\eps n/8.$ 
    
    Since the cells have diameter at most $2\cdot\eps n/1920=\eps n/960$ by \Cref{lem:bounded-X}, \Cref{lem:bounded-chi} gives $\Ex[\bchi]\leq \eps n^2/480+2n^2/m\leq \eps n^2/480+\eps n^2/240=\eps n^2/160$, so with probability at most $1/20$, $\bchi>\eps n^2/8.$
\end{proof}

\begin{lemma}\label{lem:single-clique-order}
    Suppose $G$ is $\eps$-far from interval. Under the assumptions given in this section, suppose $\pi$ is an arbitrary maximal clique ordering of $S$, $|X|\leq\eps n/8$, and $\chi\leq \eps n^2/8$. Then for a subset $\bT=\{\bt_1,\ldots,\bt_{|\bT|}\}\subset V$
    where each vertex is sampled uniformly i.i.d. from $V$, 
    with probability at least $1-3\exp(-\eps^2|\bT|/384)$, no interval representation of $G[S\cup\bT]$ extends $\pi$.
\end{lemma}
\begin{proof}
    Suppose $|\vbad|>\eps n/8$. Then with probability at most $(1-\eps/8)^{|\bT|}\leq \exp(-\eps|\bT|/8)\leq \exp(-\eps^2|\bT|/192)$, $\bT$ does not contain any vertex from $\vbad$. On the other hand, if $\bT$ contains at least one vertex from $\vbad$, $S\cup\bT$ contains an obstruction and hence by \Cref{lem:interval-graph-cannot-contain-obstructions}, no interval representation of $G[S\cup\bT]$ extends $\pi$.

    Suppose $|\emiss|>\eps n^2/8$. Then the probability that none of the unordered pairs among $(\bt_1,\bt_2),(\bt_3,\bt_4),\ldots$ is a pair in $\emiss$ is at most $(1-\eps/4)^{|\bT|/2}\leq\exp(-\eps|\bT|/8)\leq\exp(-\eps^2|\bT|/192)$. On the other hand, if $\bT$ contains a pair from $\emiss$, then the pair forms a missing-edge obstruction in $S\cup\bT$ and hence no interval representation of $G[S\cup\bT]$ extends $\pi$.

    Therefore, suppose $|\vbad|\leq\eps n/8$ and $|\emiss|\leq\eps n^2/8$. Together with the assumption in the statement, we have $(|X|+|\vbad|)\cdot n+\chi+|\emiss|\leq\eps n^2/2$. Let $\bT_1$ and $\bT_2$ denote the first and the second half of $\bT$, which are independent. Following Corollary~\ref{cor:dichotomy}, at least one of the following is true.
    \begin{enumerate}
        \item At least $\eps^2n^3/64$ three-group obstructions have all three vertices in $\vfs_\circ$. In this case, the probability that none of the unordered triples $(\bt_1,\bt_2,\bt_3),(\bt_4,\bt_5,\bt_6),\ldots$ is one of the three-group obstructions is at most $(1-3\eps^2/32)^{|\bT|/3}\leq\exp(-\eps^2|\bT|/32)$.
        \item For at least $\eps^2n^2/64$ pairs $\{u,v\}\subset\vfs_\circ$, $u,v$ form a three-group obstruction with some vertex $x\in S$. The probability that $\bT$ does not contain any such pair is at most $(1-\eps^2/32)^{|\bT|/2}\leq\exp(-\eps^2|\bT|/64)$.
        \item For at least $\eps^2n^2/192$ pairs $\{u,v\}\subset\vfs_\circ$ in the same group, $\cross(u,v)\geq\eps^2n/96$. The probability that $\bT_1$ misses all such pairs $\{u,v\}$ is at most $(1-\eps^2/96)^{|\bT|/4}\leq\exp(-\eps^2|\bT|/384)$. Suppose such a pair $\{u,v\}$ is sampled in $\bT_1$. Then $w(D_\circ(u)\backslash D_\circ(v)),w(D_\circ(v)\backslash D_\circ(u))\geq\eps^2 n/96$. If there exists some $x\in S\cap (D_\circ(u)\backslash D_\circ(v))$ and $y\in S\cap(D_\circ(v)\backslash D_\circ(u))$, then $S\cup\{u,v\}$ contains a crossing obstruction $\{x,y,u,v\}$. If $S\cap (D_\circ(u)\backslash D_\circ(v))=\emptyset$, then $w(D_\circ(u)\backslash D_\circ(v))=|D_\circ(u)\backslash D_\circ(v)|\geq \eps^2 n/96$, and with probability at most $(1-\eps^2/96)^{|\bT|/2}\leq\exp(-\eps^2|\bT|/192)$, $\bT_2$ does not contain any vertex in $D_\circ(u)\backslash D_\circ(v)$. Similarly, if $S\cap (D_\circ(v)\backslash D_\circ(u))=\emptyset$, with probability at most $\exp(-\eps^2|\bT|/192)$, $\bT_2$ does not contain any vertex in $D_\circ(v)\backslash D_\circ(u)$. Therefore, with probability at least $1-2\exp(-\eps^2|\bT|/192)$, $S\cup\bT$ contains some vertex $x\in D_\circ(u)\backslash D_\circ(v)$ and $y\in D_\circ(v)\backslash D_\circ(u)$, so $S\cup\bT$ includes a crossing obstruction. Thus, all together, with probability at most $\exp(-\eps^2|\bT|/384)+2\exp(-\eps^2|\bT|/192)\leq3\exp(-\eps^2|\bT|/384)$, $S\cup\bT$ misses all crossing obstructions $\{u,v,x,y\}$.
        \item For at least $\eps^2n/192$ vertices $u\in\vfs_\circ$, there exists some $x\in S$ in the same group such that $\cross(u,x)\geq\eps^2n/192$. With probability at most $(1-\eps^2/192)^{|\bT|/2}\leq \exp(-\eps^2|\bT|/384),$ $\bT_1$ does not contain any such vertex $u$. Suppose, on the other hand, that $\bT_1$ includes such a $u$, where $\cross(u,x)\geq\eps^2 n/192$ for some $x\in S$. Hence $w(D_\circ(u)\backslash D_\circ(x)),w(D_\circ(x)\backslash D_\circ(u))\geq \eps^2n/192.$ Similar to the above argument, with probability at least $1-2\exp(-\eps^2|\bT|/384),$ $\bT_2\cup S$ contains at least one vertex $a$ in $D_\circ(u)\backslash D_\circ(x)$ and at least one vertex $b$ in $D_\circ(x)\backslash D_\circ(u)$. By a union bound, with probability at most $3\exp(-\eps^2|\bT|/384),$ $S\cup\bT$ misses all crossing obstructions $\{u,x,a,b\}$ of this form.
        \item For some pair $\{x,y\}\subset S$ in the same group, $|D_\circ(x)\backslash D_\circ(y)|\geq \eps^2n/48,|D_\circ(y)\backslash D_\circ(x)|\geq \eps^2n/48,$ and both sets are contained in $\vfs_\circ$. With probability at most $\exp(-\eps^2|\bT|/48)$, $\bT\cap(D_\circ(x)\backslash D_\circ(y))=\emptyset$, and with probability at most $\exp(-\eps^2|\bT|/48)$, $\bT\cap(D_\circ(y)\backslash D_\circ(x))=\emptyset$. Hence with probability at most $2\exp(-\eps^2|\bT|/48)$, $S\cup\bT$ does not include a crossing obstruction formed partially by $x,y$.
    \end{enumerate}
    The five cases above give upper bounds on the probability that $S\cup\bT$ misses a certain type of obstruction. In each case the failure probability is bounded by $3\exp(-\eps^2|\bT|/384)$; if not failed, $S\cup\bT$ includes at least one obstruction and there cannot be an interval representation of $G[S\cup\bT]$ that extends $\pi$.
\end{proof}

\begin{lemma}[All clique orders at once]\label{lem:all-clique-orders-at-once}
    Suppose $G$ is $\eps$-far from interval. Under the assumptions given in this section, suppose $|X|\leq\eps n/8$ and $\chi\leq \eps n^2/8$. Then for a subset $\bT\subset V$ sampled uniformly i.i.d. from $V$ of size $|\bT|\geq \frac{384|S|}{\eps^2}\log(30|S|)$, with probability at least $9/10$, $G[S\cup\bT]$ is not an interval graph.
\end{lemma}
\begin{proof}
    Notice that the skeleton $S$ has at most $|S|$ many maximal cliques, hence there can be at most $|S|!$ maximal clique orderings. For each maximal clique ordering $\pi$, by \Cref{lem:single-clique-order}, the probability that there is an interval representation of $G[S\cup\bT]$ that extends $\pi$ is at most $3\exp(-\eps^2|\bT|/384)$. By a union bound, the probability that there is an interval representation of $G[S\cup\bT]$ that extends at least one maximal clique ordering of $S$ is at most $|S|!\cdot3\exp(-\eps^2|\bT|/384)\leq 1/10$.
\end{proof}

\begin{figure}
\begin{framed}
    \textbf{The Interval Tester.} Given query access to a graph $G$, if $G$ is an interval graph, the tester outputs ``accept'' with probability at least $99/100$; if $G$ is $\eps$-far from being an interval graph, the tester outputs ``reject'' with probability at least $4/5$.

    \textbf{Input:} Error parameter $\eps\in(0,1/3)$ and query access to vertices and edges of a graph $G=(V,E)$.
    \\\textbf{Output:} ``accept'' or ``reject''.

    $\INTT(\eps)$:
    \begin{enumerate}
        \item Run $\NT(\delta=\eps^2,\rho=\eps/1920,\lambda=\eps/480,\eta=1/100)$. If the subroutine returns ``reject'', halt and output ``reject''. Otherwise, the subroutine returns a subset $\bS_2$.
        \item Let 
        \[
        m:=\max\left\{1+\frac{1}{\eps^2}\log\left(\frac{480}{\eps}\right),\frac{480|S_2|}{\eps}\right\}
        \]
        and sample 
        \[
        m+\frac{384\cdot m}{\eps^2}\log(30\cdot m)
        \]
        vertices $\bV'$ uniformly i.i.d. from $V$. If $G[\bV']$ is an interval graph, output ``accept'', otherwise output ``reject''.
    \end{enumerate}
\end{framed}
\caption{The $\INTT$ algorithm.}
    \label{alg:interval-tester}
\end{figure}

\begin{proof}[Proof of Theorem~\ref{thm:main}]
    We may assume $\eps<1/3$ (otherwise, run the tester with $\eps=1/3$, since a graph that is $\eps$-far from interval is also $1/3$-far from interval), so that $\delta=\eps^2<1/8$ as required by $\NT$. Suppose $G$ is an interval graph. Then $\INTT$ outputs ``reject'' only if the subroutine $\NT$ outputs ``reject''. By \Cref{lem:net-test-alg}, the subroutine outputs ``reject'' with probability at most $1/100$.

    Suppose $G$ is $\eps$-far from an interval graph. By \Cref{lem:net-test-alg}, if the subset $\bS_2$ sampled in the subroutine $\NT$ satisfies
    \begin{align}\label{eq:S2-nearly-covers}
    |\{v\in V_2^\delta:d(v,\bS_2)>\eps n/1920\}|>\eps n/480,
    \end{align}
    then the subroutine rejects with probability at least $99/100$. Suppose, on the other hand, that $|\{v\in V_2^\delta:d(v,\bS_2)>\eps n/1920\}|\leq\eps n/480.$ Let $\bS$ be the first $m$ vertices sampled in $\bV'$. Then by \Cref{lem:large-S-is-a-good-skeleton}, with probability at least $9/10$, $|\bX|\leq\eps n/8$ and $\bchi\leq \eps n^2/8$. Suppose $|\bX|\leq\eps n/8$ and $\bchi\leq \eps n^2/8$; let $\bT$ be the following $384\cdot m\cdot\log(30\cdot m)/\eps^2$ vertices in $\bV'$. By \Cref{lem:all-clique-orders-at-once}, with probability at least $9/10$, $G[\bS\cup\bT]$ is not an interval graph. By a union bound, $\INTT$ outputs ``reject'' with probability at least $4/5$, regardless of whether $\bS_2$ satisfies inequality \eqref{eq:S2-nearly-covers} or not.  

    The subroutine $\NT$ samples 
    \[
    m'=O\left(
    \left(\frac{1}{\eps}+\frac{\sqrt{\delta}}{\eps^2}\right)
    \frac{1}{\eps}
    \cdot\log\left(\frac{1}{\eps}+\frac{\sqrt{\delta}}{\eps^2}\right)+\frac{1}{\delta}\log\left(\frac{1}{\eps}\right)
    \right)=O\left(\frac{1}{\eps^2}\log\left(\frac{1}{\eps}\right)\right)
    \]
    vertices and $|\bS_2|\leq m'$. Thus 
    \[
        m:=\max\left\{1+\frac{1}{\eps^2}\log\left(\frac{480}{\eps}\right),\frac{480|S_2|}{\eps}\right\}
        =O\left(
        \frac{1}{\eps^3}\log\left(\frac{1}{\eps}\right)
        \right)
    \]
    and hence the tester samples $O(\log^2(1/\eps)/\eps^5)$ vertices.
\end{proof}

\bibliography{bib}
\bibliographystyle{alpha}
\end{document}